\ifdefined\pdfminorversion\pdfminorversion=7\relax\fi
\documentclass[aps,prl,reprint,amsmath,amssymb,superscriptaddress,nofootinbib,floatfix]{revtex4-2}
\usepackage{graphicx,microtype}
\usepackage{amsthm}
\usepackage[hidelinks,hyperfootnotes=false]{hyperref}

\newcommand{\papertitle}{Doubly Exponential Quantum Channel Discrimination with One Qubit of Memory}
\hypersetup{pdftitle={\papertitle},pdfdisplaydoctitle=true,bookmarksnumbered=true}
\newcommand{\ket}[1]{|#1\rangle}
\newcommand{\bra}[1]{\langle #1|}
\newcommand{\A}{\mathcal A}
\newcommand{\B}{\mathcal B}
\newcommand{\M}{\mathcal M}
\newcommand{\D}{\mathcal D}
\newcommand{\sS}{\mathcal S}
\newcommand{\tr}{\operatorname{Tr}}
\newcommand{\Span}{\operatorname{span}}
\newcommand{\topic}[1]{\par\textit{#1.}\enspace\ignorespaces}
\newcounter{mainpart}
\newcommand{\parthead}[1]{\par\medskip\stepcounter{mainpart}\pdfbookmark[1]{#1}{mainpart.\themainpart}\noindent\textbf{#1}\par\smallskip\noindent\ignorespaces}
\newtheoremstyle{letter}{\medskipamount}{\medskipamount}
  {\normalfont}{}{\bfseries}{}{\newline}
  {\thmname{#1}\thmnumber{ #2.}\thmnote{ \normalfont\itshape(#3)}}
\theoremstyle{letter}
\newtheorem{theorem}{Theorem}
\newtheorem*{sharingrestatement}{Theorem~\ref{thm:sharing}.}
\begin{document}
\title{\papertitle}
\author{Roi Vence-Nogueira}
\affiliation{School of Mathematical Sciences, Peking University, Beijing, China}
\begin{abstract}
Doubly exponential discrimination needs only one memory qubit. For any two distinct finite-dimensional memoryless channels, only $P_n=e^{-Lh^n+O(n)}$ lies between exponential decay and finite-shot certainty, while parallel tests, no matter how entangled, have error $\ge e^{-O(n\log n)}$. Even memories with zero quantum capacity can keep doubly exponential decay, while a weakly dephasing qubit memory can force it back to exponential decay. We fully classify these three regimes, and provide a simple two-spin detector that realizes this regime.
\footnote{The main results have been formally verified in Lean~4, available at \url{https://github.com/RoidaVinci/dblexpquantumchanneldiscr}, together with an interactive companion website.}
\end{abstract}
\maketitle

Consider a detector with two inputs, each receiving a spin-$1/2$ particle. At each measurement step, the detector selects independently with equal probability one of the two spins for an $X$ measurement, and performs a $Z$ measurement on the other. The detector reports both outcomes in a fixed but unknown order, either always the $X$ outcome first or the $Z$ outcome first. Can we determine which?

When the two measured spins have the same sign, the report order reveals nothing, even if the spins are entangled with some reference system. Could we prepare the spins so that the two outcomes always have opposite signs? It's possible, however both orders would give the same statistics, revealing nothing about the reporting order. Since this can happen at every measurement step, there is no experiment with a finite call budget that can determine the order with certainty.

Now keep a single reference qubit, and use it to prepare each successive pair of spins. If the signs differ even just once, the final measurement of the qubit reveals the reporting order with certainty. Otherwise, we guess, and the probability of having to guess falls \textbf{doubly exponentially}, from $1/3$ after one call to about one in four billion after just five.

\begin{figure}[t]
\includegraphics[width=\columnwidth]{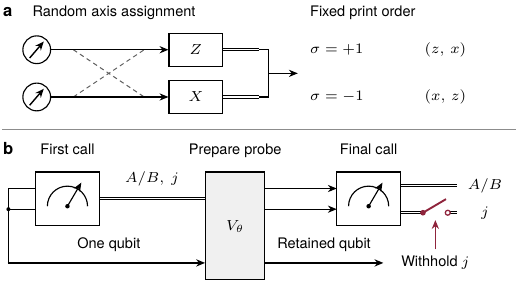}
\caption{\textbf{Discovering the order.} \textbf{a}, The detector randomly assigns the two spins to the $X$ and $Z$ measurements, and always reports the outcomes in the same order. 
\textbf{b}, A reference qubit and the first two signs guide the preparation of the next pair. A detector may also just report whether the signs agree or disagree, withholding the first sign $j$.}\label{fig:detector}
\end{figure}

\parthead{Doubly exponential decay without certainty}
Let $j=\pm1$ be the first sign, and write $A$ when the two spin signs agree and $B$ when they differ.
Set $\sigma=+1$ for $Z$ first and $\sigma=-1$ for $X$ first. 
In the basis $(c,b,a)$ the four measurement operators are:
\begin{equation}\label{eq:rows}
 A_j=\frac{\bra c/\sqrt2+j\bra a}{\sqrt2},\qquad
 B_{\sigma,j}=\frac{\bra c/\sqrt2+j\sigma\bra b}{\sqrt2} .
\end{equation}
Each measurement operator gives the unnormalized state of the reference. Randomly exchanging the spins removes interference between the singlet and the triplet. The singlet and $\ket c$ give identical measurement statistics (Appendix~\ref{app:qutrit}). 

Because $A_j$ is independent of the reporting order, two equal signs don't reveal anything about which measurement was reported first. Only $\ket b$ guarantees opposite signs, but in that case $B_{+,j}$ and $B_{-,j}$ differ only by an unobservable phase. Therefore, no finite experiment can determine the order with certainty.

The key to doubly exponential decay is that two different pure states, however close, cannot share a nonzero positive substate. Consider the probe state $\sqrt z\ket{c,0}+\sqrt{1-z}\ket{b,1}$, where the second entry denotes a reference qubit. For $0<z<1$, only equal signs leave the same reference qubit in the same state, no matter the report order, and at $z=0$, this holds for all outcomes. Let $\rho_\pm$ denote the output states of the two models, and let $M(z)=\max\{\tr Q:0\leq Q\leq \rho_+,\ Q\leq \rho_-\}$ denote the maximum trace of a positive operator common to both states, then we have:
\begin{equation}\label{eq:jump}
 M(z)=z/2\quad(0<z<1),\qquad M(0)=1 .
\end{equation}
Although the probe space is compact, \(M(z)\) can be arbitrarily close to zero without ever reaching it. This illustrates a subtle distinction between pointwise and uniform positivity in the compactness argument of Ref.~\cite{yu}, Lemma~1.

The added qubit allows us to exploit this discontinuity. When the signs are different, the reference qubit is left in a state proportional to \(\sqrt{z/2}\,\ket 0+j\sigma\sqrt{1-z}\,\ket 1.\) Since we know the first sign \(j\), its effect on the qubit can be reversed. The qubit then stores the reporting order $\sigma$ in its relative phase. It is used to prepare the next pair of spins, adjusting the coupling according to the remaining number of measurements. If the signs differ at least once during the experiment, the final qubit state is $(\ket 0+\sigma\ket 1)/\sqrt2$, and a measurement along $X$ reveals the reporting order with certainty.

Start the memory in $\ket0$. Prepare each pair of spins with the isometry $V_\theta$ of Fig.~\ref{fig:detector},
\begin{equation}\label{eq:encode}
 \begin{aligned}
 \ket0&\longmapsto\cos\theta\ket{c,0}+\sin\theta\ket{b,1},\\
 \ket1&\longmapsto\ket{a,1} .
 \end{aligned}
\end{equation}
The last entry is the retained qubit. Multiply its $\ket1$ amplitude by the reported sign $j$, then interchange its levels on $B$. After the last correction, measure the qubit in the $X$ basis.

The only scenario we need to guess is if the signs agree at every step. Let $Z_\ell$ be the probability that this happens after $\ell$ calls. Working backwards from the final measurement gives (Appendix~\ref{app:squaring}):
\begin{equation}\label{eq:square}
 Z_0=1,\qquad Z_{\ell+1}=\frac{Z_\ell^2}{1+2Z_\ell},\qquad
 Z_n=\frac{1}{2^{2^n}-1} .
\end{equation}
Since we guess incorrectly half the time, the error probability is \(Z_n/2\). With each extra call, the probability of having to guess falls below the square of its previous value, leading to \textbf{doubly exponential decay}. 

\parthead{Three regimes of channel discrimination}
Adaptive tests are able to distinguish some channels perfectly in two calls,  even in circumstances where parallel tests fail ~\cite{harrow,measurements}. Feedback can improve finite error exponents ~\cite{salek}. In our work, no finite adaptive test is perfect, yet $-n^{-1}\log P_n$ still diverges. This reveals an additional regime of discrimination and refines the dichotomy proposed in ~\cite{yu}, which discarded superexponential discrimination. How fast can the error fall in the gap between exponential decay and certainty?

Suppose we are given access to one of two known memoryless quantum channels, chosen with equal probability, mapping between the same finite-dimensional input and output spaces. Allow a test to interleave $n$ ordinary calls with any arbitrary quantum operations, ancillary systems and classical records~\cite{testers}, but without access to the channel environment. Let $P_n$ and $P_n^{\rm par}$ be the minimum average error probabilities over adaptive and parallel strategies, respectively, using \(n\) channel calls.

Two properties determine the error regime. The first is whether the identity belongs to $\sS=\Span\{A^\dagger B:A\in\A,B\in\B\}$, where $\A$ and $\B$ denote the Kraus spans of the two channels. The second is the height of a sequence of subspaces, defined recursively from the full input space $H_0$ by
\begin{equation}\label{eq:chain}
 \D_j=(\A|_{H_j})\cap(\B|_{H_j}),\qquad
 H_{j+1}=\bigcap_{D\in\D_j}\ker D .
\end{equation}
At each step, the inputs annihilated by all the operators common to the restricted Kraus spans are retained. The height $h$ is the smallest index for which $H_h=0$, or $\infty$ if none exists. Duan, Feng and Ying used this construction to characterize perfect discrimination~\cite{duan}. Here, we show that this height also governs the rate of error decay.

\begin{theorem}[Classification of discrimination rates]\label{thm:classification}
Assume the two channels are distinct. 

\begin{itemize}
    \item If $I\in\sS$ or $h=1$, then $-\log P_n=\Theta(n)$.
    \item If $I\notin\sS$ and $h=\infty$, a finite test is perfect.
    \item In the remaining case, $I\notin\sS$ and $2\le h<\infty$, the error is positive for every finite $n$ and
\begin{align}
 -\log P_n&=Lh^n+O(n),\qquad 0<L<\infty,\label{eq:rate}\\
 -\log P_n^{\rm par}&\le 2(h-1)n\log n+O(n).\label{eq:par}
\end{align}
where the constant $L$ depends only on the two Kraus spans. One qubit carried between calls is enough to attain Eq.~(\ref{eq:rate}), including its coefficient $L$. For every integer $h\ge2$ there are measurements attaining Eq.~(\ref{eq:par}) to within $O(n)$.
\end{itemize}
\end{theorem}

Therefore, the number of calls needed to reach error $\epsilon$ is $\log_h \log(1/\epsilon)+O(1)$ with feedback and at least of order $\log(1/\epsilon)/\log \log(1/\epsilon)$ in parallel. The doubly exponential regime is sensitive to noise, and an arbitrarily small admixture of completely depolarizing noise makes both Kraus spans full, restoring the exponential decay predicted in this setting by~\cite{yu}. However, perturbations
that preserve both Kraus spans leave even the leading
coefficient $L$ and the double-exponential unchanged.

For every $h\ge2$, there exist channel pairs for which $-\log P_n^{\rm par}=2(h-1)n\log n+O(n)$. Therefore, the parallel Chernoff exponent can be infinite even when perfect discrimination is impossible in a finite amount of calls, solving a question posed by Salek, Hayashi and Winter~\cite[Sec.~IV.A]{salek}. 

For the spin detector, $-\log P_n^{\rm par}=\Theta(n)$. Passing a single qubit between two batches of parallel calls increases this scaling to $\Theta(n^2)$. More generally, for fixed $k\ge2$ parallel batches this scaling becomes $-\log P=(\log 3)(n/k)^k+O_k(n^{k-1}\log n)$ (Appendix~\ref{app:batches}).

How often must we use feedback? In the intermediate regime, a batch of $m$ parallel calls has height $1+m(h-1)$. For the spin detector, sending two pairs of spins at once gives a base of $\sqrt{3}$ per call. Even if we choose the batch sizes as we go, a positive doubly exponential rate per call requires a number of batches proportional to $n$. One qubit between batches of nearly equal sizes attains the optimal rate (Appendix~\ref{app:rounds}).

\parthead{Why does the error decay doubly exponentially?}
Why does the height $h$ determine the rate of error decay? To answer this question, we work backwards from perfect discrimination.

Suppose Alice knows which channel we are given, and prepares a qubit in one of two states, $\ket{\psi_0}$ or $\ket{\psi_1}$, one for each channel. How close can these states be while still allowing us to identify the channel with full certainty after $n$ calls? Let $c_n$ be the largest possible overlap $|\langle\psi_0|\psi_1\rangle|$ that still allows perfect discrimination after $n$ calls. With no calls left, both states must be orthogonal, so $c_0=0$.

Suppose we can do $n+1$ calls. After the first call, the resulting qubit can serve as Alice's initial qubit for the next remaining $n$ calls. We want to know how much one single call can separate two similar states. Suppose their overlap after the call is $s$. We denote the largest possible overlap they could have had before the call by $g(s)$. We may entangle the probe with a reference system, but the preparation and processing must be independent of which channel is present. The same argument holds at any step, so we obtain:
\begin{equation}\label{eq:backward}
 c_{n+1}=g(c_n).
\end{equation}
Even when the channel outputs are mixed, the conversion criterion of Duan, Feng and Ying~\cite{duan} allows us to transform them into two pure states of the required overlap whenever the support condition is satisfied (Appendix~\ref{app:comparison}). The two pure states span at most a two-dimensional subspace, so they can be stored losslessly in a single qubit.

For the particular spin detector described before, \(g(s)=1-(1-s)^2/2\) (Appendix~\ref{app:squaring}), giving \(1-c_n=2^{1-2^n}\), \(h=2\) and \(L=\log 2\).

Why does an integer power appear for every pair in the intermediate regime? Two output states can be converted to a prescribed pure pair of overlap $s$ if and only if every unit vector in one output support has overlap at most $s$ with every unit vector in the other~\cite{duan}. In order to separate the supports by even a small angle, nearly identical inputs must put little weight on directions where the channels have a common Kraus operator. On the remaining space, a new common operator may appear. Each repetition of this constraint costs one power of the desired deficit. Matching probes distribute their weight over these successive subspaces (Appendix~\ref{app:power}). The result is
\begin{equation}\label{eq:power}
 1-g(1-\delta)\asymp\delta^h\qquad(\delta\downarrow0),
\end{equation}
where the ratio is bounded above and below by positive constants. For $I\notin\sS$, the iteration moves toward one. Writing $x_n=-\log(1-c_n)$ gives $x_{n+1}=hx_n+O(1)$, hence $x_n=Lh^n+O(1)$.

The actual tester receives no hint. It can prepare the normalized sum of the two hypothetical initial states, with phases aligned. Each wrong-decision effect annihilates its own ideal input. The component perpendicular to that input has squared length $(1-c_n)/2$, giving the upper bound in
\begin{equation}\label{eq:sandwich}
 e^{-O(n)}(1-c_n)\le 2P_n\le 1-c_n .
\end{equation}
The lower bound is what makes the argument a classification. An experiment might accept a small probability of error at each step instead of attempting exact conversions. To include all such experiments we propagate a lower bound on the error backward through the tester. Its overlap threshold evolves by the very same map $g$. Its slope can shrink, but it costs only $O(n)$ in the negative log error (Appendix~\ref{app:error}). This also explains why changing the weights of the Kraus operators while keeping their spans fixed leaves $L$ unchanged.

Parallel probes face a different constraint. Weighting the common operators at depth $j$ by $w^j$ makes the two channel dilations nearly agree after a common rescaling of each input subspace. Choosing $w$ proportional to $1/n$ keeps their tensor powers close even on an entangled input. The smallest surviving amplitude is of order $w^{(h-1)n}$ up to exponential factors. Squaring it gives the coefficient in Eq.~(\ref{eq:par}). Appendix~\ref{app:parallel} gives the bound and a family attaining it.

\parthead{What must the memory preserve?}
The ability to transmit arbitrary quantum states can rank two memories in the opposite order from their performance in this experiment. Allow one use of the memory between calls, unlimited classical records and no other quantum link. A device that keeps one of two symmetric qubits has zero quantum capacity~\cite{smith}, but still preserves doubly exponential discrimination. On the other hand, a qubit subject to an arbitrarily small fixed probability of phase flip can have capacity arbitrarily close to one qubit per use~\cite{dephase}, and nonetheless permits only exponential decay. Appendix~\ref{app:tensor} gives the sharing threshold and Appendix~\ref{app:capacity} proves the comparison on the same spin detector.

Call a memory $m$-shareable if a joint device can deliver its output marginally to $m$ receivers, and let $P_n^{[m]}$ be the infimum error when any finite-dimensional $m$-shareable memory is allowed between calls alongside unlimited classical records. Write $\B_m$ for the fixed memory that keeps one of $m$ symmetric qubits.

\begin{samepage}
\begin{theorem}[Memory shareability threshold]\label{thm:sharing}
For $I\notin\sS$ and $h>1$ put
\begin{equation}\label{eq:cutoff}
 m_* = \inf_{0<u<1,\ g(u)<1}\frac{\log u}{\log g(u)},
 \qquad \inf\varnothing=\infty .
\end{equation}
For $m<m_*$, the fixed memory $\B_m$ attains the unrestricted regime. At finite height $-\log P_n^{[m]}=L_m h^n+O(n)$ with $L_m>0$ and $L_1=L$. At infinite height a finite test is perfect. For $m\ge m_*$, $-\log P_n^{[m]}=\Theta(n)$. Exponential pairs stay exponential for every $m$.\par
\end{theorem}
\end{samepage}

Suppose $t$ is the largest overlap of two hints allowing a perfect continuation. Their $m$-fold products have overlap $t^m$. This is the largest overlap we can allow before storage with any $m$-shareable memory (Appendix~\ref{app:tensor}). The backward iteration therefore becomes $c_{n+1}^{[m]}=g((c_n^{[m]})^m)$, starting at zero. For the spin detector, a memory whose output can be shared among four receivers still allows doubly exponential discrimination. Requiring a fifth receiver reduces the best possible decay to exponential, whatever the dimension of the memory (Appendix~\ref{app:five}).

Small quantum memories can gather information coherently~\cite{gather}. On the spin detector a single qubit also attains the exact minimum error at every finite budget (Appendix~\ref{app:optimum}). With two calls the protocol in Appendix~\ref{app:squaring} has error $1/30$. Optimizing the angles gives $P_2=2.6003\%$ to the precision shown. For comparison, every two-call parallel experiment has error at least $4.356\%$, and every experiment carrying only classical records between calls has error at least $4.289\%$.

In every optimal strategy, once the next probe is ready, all systems, records and random keys outside it jointly give only a fair guess.

Suppose the detector reports whether the spins agree on call $k$ but withholds $j$ before anyone can act on it or copy it (Fig.~\ref{fig:detector}). Start with \emph{any} strategy optimal for intact readings. Before the sign is used, exchanging the two settings is equivalent to flipping that sign alone in the entire joint state (Appendix~\ref{app:readout}). The agreement bit and everything the experimenter still holds now have identical joint states under the two settings. Even with the best possible recovery, the minimum error is exactly $P_{n-k}$. In particular, losing the last sign takes the error from $P_n$ to $1/2$.

\parthead{Conclusion}
We fully classify Quantum channel discrimination regimes, providing a full classification that distinguishes exponential, doubly-exponential and exact discrimination. The geometry of the Kraus spaces determines how rapidly two quantum channels can be distinguished. Even a memory with zero quantum capacity can sustain doubly exponential discrimination. How much of this advantage survives at finite experimental precision remains an open question.

\topic{Verification and data}
The \href{https://github.com/RoidaVinci/dblexpquantumchanneldiscr}{Lean~4 attachment} covers the formal verification of the classification, parallel bound and sharing theorem. The results in Appendices~\ref{app:rounds} and~\ref{app:signal} and the spin readout, loss and finite-trial results are proved separately in the manuscript. The repository also contains an animated companion presentation of the results.

\topic{AI Statement}
LLMs have been used to produce the Lean~4 verification, whose specifications were subsequently reviewed and confirmed by the author. In conversation with LLMs, much of the computations in the appendices have been developed, the arguments have been significantly simplified and strengthened, and the writing has been polished. The author has verified all results and takes full responsibility for the content of this paper.

\bibliographystyle{apsrev4-2}
\bibliography{references}
\onecolumngrid
\clearpage
\twocolumngrid
\appendix
\setcounter{secnumdepth}{2}
\renewcommand{\thesubsection}{\thesection.\arabic{subsection}}
\makeatletter
\renewcommand{\p@subsection}{}
\makeatother

\newcounter{proofpart}
\renewcommand{\topic}[1]{%
  \par\stepcounter{proofpart}\leavevmode
  \pdfbookmark[3]{#1}{appdetail.\arabic{proofpart}}%
  \textit{#1.}\enspace\ignorespaces}

\section{The laws of quantum channel discrimination}\label{app:laws}

How much does one more call help us discriminate? To make the question precise, suppose Alice knows which channel we face. She gives us a qubit prepared in one of two pure states, one for each channel. By their overlap we mean the absolute value of their inner product. At zero overlap we can tell the states apart immediately. At overlap one they are identical and tell us nothing.

With $n$ calls left, let $c_n$ be the largest overlap for which we can still finish without making a mistake. The closer $c_n$ is to one, the less we need from Alice.

We first find how $c_n$ changes with one more call. Then we show why the same number controls the error when we get no hint at all. Finally we ask what changes when all the probes must be prepared at once.

\subsection{How much help makes a perfect test possible?}\label{app:comparison}

\topic{After the first call}
The first call leaves us with one of two states $\rho,\sigma$, including any reference we kept. Both can be mixed. When can we replace them by a pair of pure qubit states and still be sure of the answer?

Suppose the same pure state occurs with positive weight in both mixtures. If this component occurs we have learned nothing. More generally, take one pure state from each mixture. The same test must work for every such pair. Even one error of positive probability would contribute to its overall error.

Which vectors count? The support of $\rho$ is the span of its eigenvectors with positive eigenvalue. \emph{Every} unit vector in this span can occur in a mixture for $\rho$. Indeed, if $\lambda$ is the smallest positive eigenvalue, subtracting $\lambda\ket u\bra u$ leaves a positive matrix for any such $u$. We can therefore write $\rho$ as a mixture that includes $u$ with weight $\lambda$, even when $u$ is not an eigenvector.

So if $n$ calls remain, every unit vector in the first support must have overlap at most $c_n$ with every unit vector in the second. Otherwise those two vectors would be a pair of hints closer than the definition of $c_n$ allows. Two vectors span at most two dimensions, whatever the size of the apparatus.

\topic{How to keep just a qubit}
Now suppose all these overlaps are at most $s$. Can one device convert \emph{every} vector in the first support to $\ket x$ and every vector in the second to $\ket y$, with $\langle x|y\rangle=s$? The following construction~\cite{duan} shows how. The device may discard an auxiliary system. That system must carry away just enough information to preserve the original inner products.

For orthonormal bases $u_i,v_j$ of the two supports the required action is
\[
 u_i\longmapsto\ket x\otimes e_i,\qquad
 v_j\longmapsto\ket y\otimes f_j .
\]
The vectors $e_i$ must be orthonormal, and so must the $f_j$. To preserve the inner products across the two bases we need
\[
 s\langle e_i|f_j\rangle=\langle u_i|v_j\rangle .
\]
If $s=0$ the supports are orthogonal and we simply measure which one we have. Otherwise the auxiliary overlaps must form the matrix $C_{ij}=\langle u_i|v_j\rangle/s$. Its operator norm is at most one. Indeed, for unit vectors of coefficients $a,b$, the number $a^\dagger C b$ is the inner product of two unit superpositions from the two supports, divided by $s$.

To realize any such matrix, take the columns of
\[
 \begin{pmatrix}I\\0\end{pmatrix}
 \quad\text{and}\quad
 \begin{pmatrix}C\\\sqrt{I-C^\dagger C}\end{pmatrix}
\]
as the two families. The lower block completes the second family to orthonormal columns without changing its overlaps with the first. All inner products are now correct. The proposed map therefore preserves the norm of every superposition, so it is an isometry on the span. Discarding the auxiliary system leaves just the desired qubit, even for mixtures of these inputs.

Taking $s=c_n$ answers the question. We can replace the mixed states by precisely the pair of hints needed for the remaining $n$ calls. The same construction lets us increase the overlap of any pure pair, a fact we will use again.

\topic{Preparing the probes}
We may keep any system that the preparation would throw away. For example, we can store a measurement result in an extra register and use it to control the next operation. Ignoring the register reproduces the original experiment. Keeping all these systems lets us describe the preparation by an isometry, so the two possible probes $u,v$ have the same inner product as Alice's states. Conversely, any two probes with that inner product can be prepared by an isometry.

Write the first channel as $\rho\mapsto\sum_i A_i\rho A_i^\dagger$. The matrices $A_i$ are its Kraus operators. On a pure probe $u$ the output is a mixture of the vectors $A_i u$, with their squared lengths giving the probabilities. Here and below the operators leave the reference alone.

To test the whole output support we need all linear combinations of these vectors. Each has the form
\[
 \sum_i a_i A_i u=Au,\qquad A=\sum_i a_i A_i .
\]
The set of matrices $A$ obtained this way is the Kraus span $\A$. Likewise the second output support consists of the vectors $Bv$ with $B\in\B$.

We can now state the one-call problem. Given an upper limit $s$ on output overlap, how close can the inputs be? To find this largest overlap $g(s)$, maximize $|\langle u|v\rangle|$ over unit probes subject to
\begin{equation}\label{eq:angle}
 |\langle Au|Bv\rangle|\le s\|Au\|\,\|Bv\|
 \quad(A\in\A,\ B\in\B).
\end{equation}
We can choose the phase of $v$ so the overlap we maximize is real and nonnegative. With $n$ calls still to come, the preceding argument gives
\[
 c_0=0,\qquad c_{n+1}=g(c_n).
\]
This is Eq.~(\ref{eq:backward}). After each call the conversion above gives us the qubit we need for the next one. Ref.~\cite[Definition~3]{duan} fixes the input overlap $q$ and minimizes the largest overlap of the output supports, say $\phi(q)$. We fix the output tolerance $s$ and ask for the largest admissible $q$, so $g(s)=\max\{q:\phi(q)\le s\}$ with our choice of reference below.

\topic{Why there is a maximum}
For input dimension $d$, expand each probe in the input basis, $u=\sum_i\ket i u_i$ and $v=\sum_i\ket i v_i$. The $2d$ reference vectors that appear here span at most $2d$ dimensions. Thus a reference of this size suffices for both probes together. The constraints in Eq.~(\ref{eq:angle}) are closed, even when an image vanishes. We are maximizing a continuous function over a closed subset of two finite-dimensional unit spheres. The maximum is therefore attained.

There is also a convenient way to compute it. For fixed $s$, Eq.~(\ref{eq:angle}) is equivalent to
\begin{equation}\label{eq:gram}
 2\operatorname{Re}\langle Au|Bv\rangle
 \le s\big(\|Au\|^2+\|Bv\|^2\big)
\end{equation}
for every $A,B$. One direction uses $2ab\le a^2+b^2$. For the other, we are free to rescale the two operators to give unit output vectors and to align their phases.

We only need the inner products of the $2d$ reference vectors. Their table, the Gram matrix, can be any positive semidefinite matrix with trace one in each diagonal block. To recover vectors from such a table use the columns of its positive square root. Equation~(\ref{eq:gram}) is linear in the entries of the table. To impose the inequality for all $A,B$, expand them in their Kraus lists. The difference between the right and left sides is a quadratic form in their coefficients. Requiring its matrix to be positive semidefinite gives a finite semidefinite program for $g(s)$.

\topic{When a call helps}
Suppose $I\notin\sS$, where $\sS$ is the span of the products $A^\dagger B$. We want to increase the input overlap while leaving \emph{every} output inner product unchanged. These quantities are values of the same linear function,
\[
 Z\longmapsto\langle u|Z|v\rangle,
\]
at $I$ and at $A^\dagger B$, respectively. The assumption says precisely that we can vary the first value independently of the others.

To realize this freedom, entangle the input with the same two families of auxiliary vectors as before,
\[
 u=\frac1{\sqrt d}\sum_i\ket i e_i,\qquad
 v=\frac1{\sqrt d}\sum_j\ket j f_j .
\]
Each family is orthonormal. We can vary their mutual overlaps $C_{ij}=\langle e_i|f_j\rangle$ while keeping both output norms fixed. As we saw above, any $C$ of norm at most one works. Direct substitution gives
\[
 \langle u|Z|v\rangle=\frac1d\sum_{ij} Z_{ij}C_{ij}.
\]
With $C=sI$ the probes have overlap $s$. The output inner product is $s$ times what it would be with identical probes, so Eq.~(\ref{eq:angle}) holds by Cauchy--Schwarz.

Choose a linear function on matrices that vanishes on $\sS$ and is positive at $I$. To do so, extend a basis of $\sS$ by $I$ and then to a full basis, and take the coefficient of $I$. Represent a small positive multiple of this function by a matrix $C_0$ in the last display, scaled to have norm at most one. Write $\kappa>0$ for its value at $I$.

Now take $C=sI+(1-s)C_0$. Its norm is still at most one. Neither output norm changes, because each reference family is still orthonormal. The cross terms for $A^\dagger B$ are unchanged by construction. The resulting input overlap gives
\[
 g(s)\ \ge\ s+(1-s)\kappa .
\]
Consequently every call reduces the remaining gap to one by at least a fixed fraction.

\topic{Reaching certainty in finitely many calls}
If $g(s)=1$ for some $s<1$, the two probes can be identical. Then any operator common to both Kraus spans must kill this probe. Otherwise its image would be a nonzero vector in both supports and have overlap one with itself.

Recall the construction in Eq.~(\ref{eq:chain}). We start with the whole input space $H_0$. We keep in $H_1$ just the directions killed by every common operator. On this smaller space two previously different operators can agree. We again keep only the directions killed by all such agreements, obtaining $H_2$, and continue. The probe above must lie in $H_1$ on the input side, then in $H_2$, and so on. This is impossible if $H_h=0$.

At infinite height the decreasing spaces eventually stop shrinking at a nonzero space $H$. At this point any two operators that agree on $H$ must both vanish there. Choose an orthonormal basis of $H$ and send one half of
\[
 \ket{\Omega_H}=\frac{1}{\sqrt{\dim H}}
              \sum_{i=1}^{\dim H}\ket i\ket i
\]
through the channel. Why keep the other half? If $A\Omega_H=B\Omega_H$, taking the coefficient of each reference label $i$ gives $A\ket i=B\ket i$. Hence the operators agree on $H$ and the common output vector is zero.

The two output supports therefore have no nonzero vector in common. Their unit spheres are compact, so the largest overlap is attained and must be some $s_*<1$. When $I\notin\sS$, the fixed fractional improvement just proved brings $c_n$ above $s_*$ in finitely many steps. The probe $\Omega_H$ then gives $c_{n+1}=1$. We no longer need Alice.

\subsection{What if we allow a small error?}\label{app:error}

We can run Alice's protocol even when she gives us no hint. Align the phases of her two states and prepare their normalized sum. Its squared overlap with either state is $(1+c_n)/2$. The measurement giving a wrong answer has zero probability on the corresponding ideal state. Only the perpendicular component can contribute, so
\[
 2P_n\le 1-c_n .
\]
Could an experiment designed from the outset to allow errors do much better? We will prove that for $I\notin\sS$ and $2\le h<\infty$ the improvement factor is at most exponential in $n$. On the scale of Eq.~(\ref{eq:rate}), this leaves the coefficient $L$ unchanged.

\topic{Two cases we can settle directly}
If $h=1$, every probe has a positive chance of leaving exactly the same state under either channel. We need a lower bound on this chance that works for \emph{all} probes.

Take a basis $D_i$ of the common Kraus span $\A\cap\B$. We can include the same list $\epsilon D_i$ among the Kraus operators of both channels for a sufficiently small fixed $\epsilon>0$. To see why, write each $D_i$ as a linear combination of the first channel's Kraus operators. Scale the coefficient matrix until its norm is at most one. As in Appendix~\ref{app:comparison}, extra rows can complete its columns to an orthonormal family. Mixing a Kraus list by such a matrix leaves the channel unchanged, since summing over the new rows restores the original inner products. Do the same for the other channel, using the smaller of the two scales.

The probability of this common part is the expectation of $\epsilon^2\sum_i D_i^\dagger D_i$. Its smallest eigenvalue $\eta$ is positive, since $H_1=0$ means no direction is killed by all the $D_i$. This holds also with a reference. Starting from identical inputs, the common part leaves identical states. The controls then prepare identical next inputs. With probability at least $\eta^n$ this happens on every call, forcing a fair guess on that part. Thus $2P_n\ge\eta^n$.

For $I\in\sS$ there is a different quantity that survives every call~\cite{yu}. Choose coefficients $Z_{ij}$ such that
\[
 I=\sum_{ij} Z_{ij}A_i^\dagger B_j .
\]
For the calculation, retain a register recording the Kraus index of each call. The first channel sends $u$ to $\sum_i A_i u\otimes\ket i$ and the second sends $v$ to $\sum_j B_j v\otimes\ket j$. The tester has no access to these registers. Inserting the matrix $Z$ between the two registers in the inner product gives
\[
 \sum_{ij}Z_{ij}\langle A_i u|B_j v\rangle
   =\langle u|v\rangle .
\]
Thus we can undo the last call in this inner product. The tester's operations also preserve it, because we have kept everything they discard and they leave these registers alone. Repeating the calculation with one $Z$ per call recovers the initial inner product, one.

Split this last expression according to the two decisions. In each term one of the two states gives a wrong answer. If the two error probabilities are $\alpha,\beta$, the corresponding vector lengths are $\sqrt\alpha,\sqrt\beta$, and the other lengths are at most one. Cauchy--Schwarz gives
\[
 1\le \|Z\|^n(\sqrt\alpha+\sqrt\beta),
 \qquad P\ge\frac1{4\|Z\|^{2n}} .
\]
For either case the reverse exponential bound is simple. Distinct channels give different probabilities for some fixed probe and binary measurement. Repeat it and compare the observed frequency with the midpoint of the two probabilities. The error decays exponentially by the binomial tail bound.

\topic{A bound for the rest of the experiment}
Take $I\notin\sS$ and $2\le h<\infty$. Interrupt the test just before a call. The two possible states are $u,v$. We allow their lengths to differ, so their squared lengths can include the probabilities of reaching this point. Write
\[
 S=\tfrac12(\|u\|^2+\|v\|^2)
\]
and let $E$ be the sum of the two error probabilities with those weights included. At the start $S=1$ and $E=2P$.

If the rest of the test were perfect, we would have an upper bound on the overlap. For an imperfect test, we allow that bound to be exceeded, but charge for the excess. We want a bound of the form
\begin{equation}\label{eq:line}
 E\ge r\big(\operatorname{Re}\langle u|v\rangle-tS\big).
\end{equation}
For unit vectors $t$ is the threshold above which the overlap forces an error, and $r$ is the slope. We require the bound for every input pair to the remaining test. This is what will let us apply it to different components of a mixed state.

Start at the final measurement. Split the inner product over the two decisions, just as above. The two wrong components have total squared length $E$ and the two correct components have total squared length $2S-E$. Hence for any $0<t<1$,
\[
 |\langle u|v\rangle|
 \le\sqrt{E(2S-E)}\le\sqrt{2SE}
 \le tS+\frac{E}{2t}.
\]
This gives Eq.~(\ref{eq:line}) with slope $2t$.

\topic{Going back through one call}
Suppose the rest of the test already satisfies Eq.~(\ref{eq:line}) with threshold $t$ and slope $r$. We will show that just before the call the threshold is $g(t)$. The difficulty is that the actual error is a sum over Kraus outcomes, whereas the overlap condition in Eq.~(\ref{eq:gram}) tests every linear combination of those outcomes.

For the first channel, let $F$ be the positive operator giving the probability of a wrong final answer from the state just after the call. Its contribution to $E$ is
\[
 E_0=\sum_i\|\sqrt F A_i u\|^2 .
\]
For $A=\sum_i a_i A_i$, Cauchy--Schwarz gives
\[
 \|\sqrt F Au\|^2\le\|a\|^2 E_0 .
\]
The same holds with $B=\sum_j b_j B_j$ and error $E_1$ for the other channel. Apply the bound for the rest of the test to $Au,Bv$ and use $E=E_0+E_1$. We get
\begin{align*}
 2\operatorname{Re}\langle Au|Bv\rangle
 &\le t(\|Au\|^2+\|Bv\|^2)\\
 &\quad+\frac{2E}{r}(\|a\|^2+\|b\|^2).
\end{align*}
Only the last line prevents us from using the perfect-test bound.

We can absorb that line by giving the two probes extra components that increase their lengths without changing their inner product. Use a maximally entangled unit vector $\Omega$ on the full input space. Take linearly independent Kraus lists for each channel. Such lists follow, for example, by rotating the Kraus index to turn any linear dependence into a zero row and dropping it. Then
\[
 \|A\Omega\|^2\ge\mu\|a\|^2,\qquad
 \|B\Omega\|^2\ge\mu\|b\|^2
\]
for some fixed $0<\mu\le1$. Indeed, on the unit sphere of coefficients neither image can vanish, since $\Omega$ tests every input basis vector.

Add $\sqrt{w}\,\Omega$ to each probe in two separate reference spaces, orthogonal to each other and to the original space. Choose
\[
 w=\frac{2E}{\mu tr}.
\]
The right side of Eq.~(\ref{eq:gram}) with $s=t$ increases by at least the entire last line above. Its left side stays fixed. The enlarged pair now satisfies the exact overlap condition.

Normalize these two vectors separately and use the definition of $g(t)$. Undoing the normalization gives
\begin{align*}
 \operatorname{Re}\langle u|v\rangle
 &\le g(t)\sqrt{(\|u\|^2+w)(\|v\|^2+w)}\\
 &\le g(t)S+w .
\end{align*}
Substitution for $w$ gives the promised rule for one call,
\begin{equation}\label{eq:slope}
 (t,r)\longmapsto\big(g(t),\,\mu tr/2\big).
\end{equation}
Between calls the tester can keep the systems it would discard. Its isometries preserve both lengths and inner products, so the bound passes through these controls unchanged.

\topic{The first step}
We would like to begin at $t=0$ and run Eq.~(\ref{eq:slope}) backwards $n$ times. That would give precisely $c_n$, but the slope would be zero and the bound would say nothing.

Start instead at $t_0=e^{-Cn}$ with slope $2t_0$, for a fixed large $C$. The first step gives slope $\mu e^{-2Cn}$. After that every threshold is at least $g(0)>0$, so each step costs at most another fixed factor. At the start of the experiment the two input states are identical. Writing $t_n,r_n$ for the final threshold and slope, we have
\[
 2P_n\ge r_n(1-t_n),\qquad r_n\ge e^{-O(n)} .
\]
We still owe one estimate. We need $1-t_n$ to be comparable to $1-c_n$, even though both can be doubly exponentially small. We prove this in Appendix~\ref{app:power}, after finding how $g$ behaves near one. That comparison will finish the lower bound in Eq.~(\ref{eq:sandwich}).

\subsection{Why is the base an integer?}\label{app:power}

Consider the two spins. If the signs almost never agree, nearly all the probe's weight must lie on $\ket b$. Yet on $\ket b$ alone both reporting orders give exactly the same output. The small component outside this direction carries the distinction we need.

The general calculation works the same way. We ask for output overlap at most $1-\delta$. How small can we make the input deficit
\[
 D=1-\operatorname{Re}\langle u|v\rangle
   =\tfrac12\|u-v\|^2
\]
for two unit probes? Our answer will be of order $\delta^h$. To see where the power comes from, rewrite Eq.~(\ref{eq:gram}) as
\begin{equation}\label{eq:distance}
 \|Au-Bv\|^2\ge\delta\big(\|Au\|^2+\|Bv\|^2\big).
\end{equation}
We have to pass this test for every $A\in\A$ and $B\in\B$. It is most demanding when the operators agree on the part of the input space carrying most of the probe.

\topic{Weight outside each subspace}
Let $p_j$ be the probability that a projection of the input of $u$ onto $H_j$ fails. Thus $p_0=0$ and $p_h=1$. We show that for a constant $C$ fixed by the channels,
\begin{equation}\label{eq:layers}
 \delta p_{j+1}\le C(p_j+D).
\end{equation}
In particular, $p_1$ is at most a constant times $D/\delta$, then $p_2$ is at most a constant times $D/\delta^2$. By the time we get to $p_h=1$, we must have $D\ge c\delta^h$ for some $c>0$.

To prove the step, take a basis of the operators common to the two channels on $H_j$. For each basis element choose an $A$ and a $B$ whose restrictions to $H_j$ equal that element. These operators may differ outside $H_j$. Split $u$ into its projection $u_{\rm in}$ on $H_j$ and the remainder $u_{\rm out}$. For each chosen pair,
\[
 Au-Bv=(A-B)u_{\rm out}+B(u-v).
\]
The first term has squared length at most $\|A-B\|^2p_j$, and the second at most $2\|B\|^2D$. By Eq.~(\ref{eq:distance}), $\delta\|Au\|^2$ is therefore bounded by a constant times $p_j+D$. Replacing $u$ by $u_{\rm in}$ on the left preserves this bound since $\|Au_{\rm out}\|^2\le\|A\|^2p_j$.

What does this tell us about $p_{j+1}$? On $H_j$ the chosen operators kill exactly $H_{j+1}$ in common. On the perpendicular part of $H_j$, the sum of their squared output lengths has a positive minimum on the unit sphere. The same lower bound holds with a reference by summing over its basis. Thus for some $c_j>0$,
\[
 \sum_{\text{chosen }A}\|Au_{\rm in}\|^2
 \ge c_j(p_{j+1}-p_j).
\]
Summing the preceding upper bounds and adding back $\delta p_j$ proves Eq.~(\ref{eq:layers}). There are just $h$ steps, so a single constant works throughout.

\topic{Probes attaining the bound}
The preceding bounds suggest how to prepare the probes. For instance, if $h=3$, place most of the weight on $H_2$, a fraction of order $q$ on $H_1$, and a fraction of order $q^2$ on the full space $H_0$. Only in this last, smallest component do the two probes differ. An overlap loss of $q$ there costs just $q^3$ overall.

For any finite height, let $\Omega_j$ be the maximally entangled unit vector on $H_j$ used in Appendix~\ref{app:comparison}. Keep a separate reference label for each $j$. For $0<q\le 1/2$, use the weights
\[
 w_0=q^{h-1},\qquad w_j=(1-q)q^{h-1-j}\quad(1\le j<h).
\]
They sum to one. In both probes give component $j$ the amplitude $\sqrt{w_j}$. Attach an extra qubit in $\ket0$ to every component, with a single exception. In component zero of the second probe use a unit state whose $\ket0$ amplitude is $1-q$. The input deficit is $qw_0=q^h$.

Why does this small change suffice? For any $A,B$ write
\[
 a_j=\|A\Omega_j\|^2+\|B\Omega_j\|^2,\qquad
 b_j=\|(A-B)\Omega_j\|^2 .
\]
Thus $a_j$ counts the total output weight at level $j$ before weighting by $w_j$, and $b_j$ measures how far apart the operators are there. The separate labels make the squared lengths add. In component zero the cross term is multiplied by $1-q$, so we obtain
\[
 \|Au-Bv\|^2
 =w_0\big[(1-q)b_0+q a_0\big]+\sum_{j=1}^{h-1}w_j b_j .
\]

Each $b_{j-1}$ controls $a_j$. Indeed, $b_{j-1}=0$ means $A$ and $B$ agree on $H_{j-1}$. By definition of $H_j$, both vanish on $H_j$, so $a_j=0$. This also gives a quantitative bound $a_j\le C b_{j-1}$. To see it, subtract from the pair $(A,B)$ its projection onto the subspace of pairs that agree on $H_{j-1}$. Neither quantity changes. On the remaining unit sphere $b_{j-1}$ has a positive minimum and $a_j$ a finite maximum.

Now $w_{j-1}\ge q w_j$. Each term $w_{j-1}b_{j-1}$ therefore supplies at least $q w_j a_j/C$ for the next level, with at most a factor of two lost at level zero. The extra qubit supplies $qw_0 a_0$ for level zero itself. Together,
\[
 \|Au-Bv\|^2\ge c q\sum_j w_j a_j
 = c q\big(\|Au\|^2+\|Bv\|^2\big)
\]
for a fixed $c>0$. Choosing $q=\delta/c$ for small $\delta$ gives Eq.~(\ref{eq:distance}) with input deficit $q^h$. This proves both bounds in Eq.~(\ref{eq:power}).

\topic{Where the coefficient comes from}
Assume $I\notin\sS$ and $2\le h<\infty$. The sequence $c_n$ increases to one but never reaches it. For $x_n=-\log(1-c_n)$, the power law says that $x_{n+1}-hx_n$ stays bounded, say by $M$ in absolute value. Divide by $h^{n+1}$ to see that
\[
 \left|\frac{x_{n+1}}{h^{n+1}}-\frac{x_n}{h^n}\right|
 \le \frac{M}{h^{n+1}}.
\]
The right sides have finite sum, so $x_n/h^n$ has a limit $L$. Summing from $n$ onwards and multiplying by $h^n$ gives $|x_n-Lh^n|\le M/(h-1)$. If $L$ were zero, $x_n$ would stay bounded, whereas $c_n$ tends to one. Thus $L>0$.

\topic{The effect of starting just above zero}
We now settle the point left open in Appendix~\ref{app:error}. An absolute bound on $t_n-c_n$ would be of little use. We need to control the \emph{ratio} of the two remaining gaps. We show that one step can magnify a difference in their logarithms by at most a fixed factor. The probes we just constructed give the key estimate.

\topic{Near zero}
First consider a small input to $g$. We claim
\[
 0\le g(s)-g(0)\le C s .
\]
Take optimal probes at $s$. On each product $Z=A^\dagger B$ in a fixed basis of $\sS$, the value $\langle u|Z|v\rangle$ is $O(s)$ by Eq.~(\ref{eq:angle}). We can cancel all these values at a cost $O(s)$ in input overlap. Define a linear function that takes the opposite values on the chosen basis and zero on the extra elements needed to complete a basis of all matrices. Its coefficients are $O(s)$ in any fixed basis.

Recall that the construction in Appendix~\ref{app:comparison} realizes a linear function of $Z$ as $\langle u'|Z|v'\rangle$ for unit probes if its coefficient matrix is sufficiently small. Divide our function by $Cs$ to ensure this, with $C$ fixed and large. Now append $u',v'$ to the original probes in a fresh reference space, both with amplitude $\sqrt{Cs}$. For every product in our basis the new inner product is
\[
 \langle u|Z|v\rangle+Cs\langle u'|Z|v'\rangle=0.
\]
The enlarged probes therefore pass the test at zero. Each squared norm has increased by $Cs$ and the input inner product has changed by at most $Cs$. Normalizing proves the claim.

Away from zero, for $0<s'<s$, attaching two auxiliary states of overlap $s'/s$ to the optimal probes at $s$ gives
\[
 (s'/s)g(s)\le g(s')\le g(s).
\]
This controls changes on any closed interval inside $(0,1)$. Near one we need a sharper estimate.

\topic{Near one}
Write $D(\delta)=1-g(1-\delta)$. Suppose we tighten the required separation from $\delta$ to $(1+z)\delta$, where $0\le z\le1/2$. We show that
\[
 D((1+z)\delta)\le (1+Cz)D(\delta)
\]
for all small $\delta$. The idea is to add a little of a probe that already achieves separation $2\delta$.

Take an optimal pair at $\delta$, and the explicit pair above at $2\delta$. For a fixed $A,B$ call the two values of $\|Au\|^2+\|Bv\|^2$ respectively $T$ and $T'$. We need the same mixing proportion to work for every $A,B$. This is possible because
\[
 T\le C_0 T'
\]
uniformly. Here is where the distribution over the subspaces matters. For the optimal pair, Eq.~(\ref{eq:layers}) and $D(\delta)=O(\delta^h)$ bound the weight in $H_j\ominus H_{j+1}$ by $C\delta^{h-1-j}$ for either probe. This is at most a constant times the weight $w_j$ used in the explicit pair. On $H_j$ the largest squared stretch of $A$ is at most $\dim(H_j)\|A\Omega_j\|^2$. Indeed this last quantity sums $\|A\ket i\|^2$ over any orthonormal basis of $H_j$, which we can choose to include a direction of largest stretch. Splitting $u$ into its $h$ orthogonal pieces and using $\|\sum_j z_j\|^2\le h\sum_j\|z_j\|^2$ gives
\[
 \|Au\|^2\le C\sum_j w_j\|A\Omega_j\|^2 .
\]
The same argument for $Bv$ proves $T\le C_0 T'$.

Append the explicit pair with squared amplitude $w=2C_0z$ in a fresh reference space. Before normalization the left side of Eq.~(\ref{eq:distance}) is now at least
\[
 \delta T+2\delta wT'\ge(1+z)\delta(T+wT'),
\]
because $(1-z)wT'\ge zT$. The new pair passes the tighter test. Its input deficit is a weighted average of $D(\delta)$ and a quantity of order $\delta^h$. Since $D(\delta)$ itself is at least of that order, the increase is at most $CzD(\delta)$ as claimed.

Taking logarithms, $\log(1+Cz)$ is at most a fixed multiple of $\log(1+z)$. Larger changes can be split into such steps. Thus after the first call the map
\[
 x\longmapsto-\log\big[1-g(1-e^{-x})\big]
\]
magnifies distances by at most a fixed factor $K\ge1$. The first step, starting at $0$ or $e^{-Cn}$ in overlap, makes a difference $O(e^{-Cn})$ in the logarithms since $g(0)<1$. The final difference is $O(K^{n-1}e^{-Cn})$. Choose $C>\log K$.

We have proved Eq.~(\ref{eq:sandwich}). Combining it with $x_n=Lh^n+O(1)$ gives
\[
 -\log P_n=Lh^n+O(n),\qquad
 \frac1n\log(-\log P_n)\longrightarrow\log h .
\]
All the data used to find $L$ enter through Eq.~(\ref{eq:angle}), which only involves the Kraus spans. The constants in the error bound may depend on the actual Kraus weights.

\topic{Two consequences}
The divergence of $-\log P_n/n$ means the channel Chernoff exponent is infinite. The barycentric bound in Ref.~\cite{ji} is infinite as well. Its finiteness would require a single comparison channel at finite divergence from both channels. For a candidate channel to have finite Belavkin--Staszewski divergence to both channels, its output on a maximally entangled input must be supported in both output supports. The map $A\mapsto A\Omega_0$ identifies an operator by all its columns. Thus every Kraus operator of the candidate would belong to $\A\cap\B$ and kill $H_1$. A channel cannot have zero output probability on a nonzero input.

For algebraic channel data we can also certify a numerical value of $L$. Find an integer $C\ge1$ for which
\[
 C^{-1}(1-s)^h\le1-g(s)\le C(1-s)^h
 \quad(0\le s<1).
\]
We know such a $C$ exists by the power law and continuity. To find one in principle, try successive integers. The finite optimization in Appendix~\ref{app:comparison} uses only polynomial equalities and inequalities in real and imaginary parts. Thus each trial is a statement about real polynomials that can be decided by eliminating the quantified variables~\cite{real}. This is where an exact algebraic algorithm is useful. The convergence proof above needs no such algorithm. With $M=\log C$ the earlier sum gives
\[
 |L-h^{-k}x_k|\le\frac{\log C}{(h-1)h^k}.
\]

\subsection{How close can parallel probes come?}\label{app:parallel}

With feedback we could choose the next input after seeing the previous output. A parallel experiment must choose a single input for all $n$ calls. That lets us isolate a part of the experiment in which the two possible outputs are almost identical, however entangled the input may be. We need to know both how close the outputs are and how often that part occurs.

\topic{A part of the channel we can compare}
Assume the height $h$ is finite. For each $j$ use the operator pairs from the proof of Eq.~(\ref{eq:layers}). They agree on $H_j$ and kill $H_{j+1}$. Write $A_j x$ for the vector listing all the images of $x$ under the first operators of these pairs, one image per row. Use $B_j x$ for the second list. The index $j$ here counts restrictions of the input space.

For $0<w\le1$ consider the two lists
\[
 Ux=\begin{pmatrix}A_0x\\w A_1x\\ \vdots\\ w^{h-1}A_{h-1}x\end{pmatrix},
 \qquad
 Vx=\begin{pmatrix}B_0x\\w B_1x\\ \vdots\\ w^{h-1}B_{h-1}x\end{pmatrix}.
\]
We scale all rows once by a common constant, independent of $w$, so each list can be part of its channel. Indeed each row is a fixed combination of the original Kraus operators times a weight at most one. The two matrices of coefficients therefore have bounded norm. Scale both until their norms are at most one, then complete their columns as in Appendix~\ref{app:error}. Equivalently, for channel isometries $V_A,V_B$ that retain the Kraus index,
\[
 U=(I\otimes L_w)V_A,\qquad V=(I\otimes M_w)V_B ,
\]
where $L_w,M_w$ are those two coefficient matrices. They act only on the Kraus index, which the tester never sees. Any error on the selected rows contributes to the total error.

\topic{Why the weights are successive powers}
First take $x$ in the part of $H_j$ perpendicular to $H_{j+1}$. Earlier rows vanish. Row $j$ gives the same vector for both channels, with length at least $c w^j\|x\|$ by the positive minimum used in Appendix~\ref{app:power}. Later rows need not agree, but they all carry at least one extra factor of $w$.

Now write an arbitrary $x$ as the sum of its perpendicular pieces $x_j$ in these spaces. Keep only the common contribution $w^j A_j x_j$ in row $j$. Call the resulting vector $z$. The rows are orthogonal, so
\[
 \|z\|^2\ge c^2\sum_j w^{2j}\|x_j\|^2 .
\]
For a fixed piece $x_j$ the omitted rows together have norm at most $Cw\,w^j\|x_j\|$. Summing over the $h$ pieces and using Cauchy--Schwarz shows that both $\|Ux-z\|$ and $\|Vx-z\|$ are at most a constant times $w\|z\|$. Thus for all sufficiently small $w$, with new fixed constants,
\begin{equation}\label{eq:parallelstep}
 \|Ux\|\ge c w^{h-1}\|x\|,\qquad
 \|Vx-Ux\|\le Cw\|Ux\|.
\end{equation}
The second estimate is relative to the part that survives. An absolute estimate would be useless when that part is very small.

\topic{All probes at once}
The first inequality makes $U$ injective. The second says that the linear map taking $Ux$ to $Vx-Ux$ has norm at most $Cw$. Call it $R$ and set it to zero on the orthogonal complement of the range of $U$. Thus $V=(I+R)U$.

For a joint unit probe $u$, including any reference, put $a=U^{\otimes n}u$ and $b=V^{\otimes n}u$. In going from $a$ to $b$ we may use $R$ on any subset of the calls. There are $\binom nk$ terms with $k$ uses, each of norm at most $(Cw)^k\|a\|$. Hence
\[
 \|b-a\|\le\big[(1+Cw)^n-1\big]\|a\|.
\]
Choose $w=\gamma/n$ with $e^{C\gamma}-1\le1/10$ and $\gamma$ small enough for Eq.~(\ref{eq:parallelstep}). We have kept the two outputs within a tenth of the surviving length. That length is at least $(c w^{h-1})^n$, since the smallest singular values multiply under tensor products.

Let $F$ give the wrong decision under the first channel, so $I-F$ does so under the second. For total error probabilities $\alpha,\beta$ we have $\|\sqrt F a\|\le\sqrt\alpha$ and $\|\sqrt{I-F}b\|\le\sqrt\beta$, since the selected rows are part of the channels. Applying both effects to $a$ gives
\begin{align*}
 \|a\|&\le\|\sqrt F a\|+\|\sqrt{I-F}a\|\\
 &\le\sqrt\alpha+\sqrt\beta+\|a-b\|.
\end{align*}
Consequently $P=(\alpha+\beta)/2$ is at least a fixed multiple of $(c w^{h-1})^{2n}$. Taking logarithms gives Eq.~(\ref{eq:par}). The factor of two comes from squaring an amplitude.

\topic{Measurements that attain the bound}
We construct a pair for each $h\ge2$. The first device measures in the basis $0,\ldots,h-1$. The second mixes the first $j+1$ amplitudes before reporting $j$. Its rows start as
\[
 \frac13\begin{pmatrix}
 1&0&0&\cdots\\
 1&1&0&\cdots\\
 1/2&1&1&\cdots\\
 \vdots&\vdots&\vdots&\ddots
 \end{pmatrix},
 \qquad
 \bra{r_j}=\frac13\sum_{k=0}^j\frac{\bra k}{(j-k)!}.
\]
To check that these rows describe a measurement, group the matrix by diagonals. The diagonal at distance $k$ below the main one shifts a vector $k$ places and multiplies it by $1/(3k!)$. The sum of their norms is at most $e/3<1$. Thus $\sum_j\ket{r_j}\bra{r_j}\le I$. Give the positive remainder its own outcome, which identifies the second device.

The outcomes are classical, so a common operator has to agree separately in each output row. Initially only row zero is proportional to the corresponding basis row. Its kernel removes level zero. Once the first $j$ levels have gone, row $j$ has just its diagonal entry left, whereas each later row still mixes at least two levels. Exactly one more level goes at each step, giving height $h$. Also, every product in $\sS$ has row one proportional to $(1,1,0,\ldots)$, since only matching outcomes contribute. This excludes the identity.

\topic{How to make almost every record decisive}
A record is a word $s=(s_1,\ldots,s_n)$ of outcomes. Call the sum of its entries its weight $|s|$. We give the probe zero amplitude on odd weights, so any odd record identifies the second measurement. Can we cancel all the positive even weights at its output as well?

Choose coefficients $C_l$, starting with $C_0=1$. Give word $s$ an amplitude $C_{|s|}/\prod_i s_i!$ and normalize all the amplitudes by their common length $\sqrt Z$. In the second measurement each possible input word $k$ with $k_i\le s_i$ contributes a factor
\[
 \frac1{k_i!(s_i-k_i)!}=\frac1{s_i!}\binom{s_i}{k_i}
\]
at position $i$, apart from the common factor $1/3$. Summing at fixed total input weight $l$ amounts to choosing $l$ objects from groups of sizes $s_i$. Thus the amplitude of record $s$ is
\[
 \frac{3^{-n}}{\sqrt Z\prod_i s_i!}
 \sum_{l=0}^{|s|}\binom{|s|}l C_l .
\]
Put $f(z)=\sum_l C_l z^l/l!$. The sum in this expression is $|s|!$ times the coefficient of $z^{|s|}$ in $e^z f(z)$. We want $f$ even and the even part of $e^z f(z)$ equal to one. That part is $f(z)\cosh z$, so take $f(z)=1/\cosh z$. Only the all-zero word can now occur for both devices. Guessing on it gives $P_n^{\rm par}\le1/Z$.

\topic{The probability of the zero word}
How large must $Z$ be? We only need a lower bound on one of the amplitudes, and hence on one even coefficient $C_l$. Substituting $iz$ for $z$ in $f$ gives $1/\cos z$. Its even coefficients are also those of
\[
 y(z)=\frac{1+\sin z}{\cos z}=\sum_{k\ge0}a_k z^k,
\]
since the added term is odd. We have added it because $y$ satisfies a simple differential equation,
\[
 y'=(1+y^2)/2,\qquad y(0)=1.
\]
In particular $a_0=a_1=1$, and for $k\ge1$,
\[
 (k+1)a_{k+1}=\tfrac12\sum_{j=0}^{k}a_j a_{k-j}.
\]
This gives $a_k\ge2^{-k}$ by induction. Indeed, if the bound holds through $k$, each of the $k+1$ products is at least $2^{-k}$. For even $l$ we therefore have $|C_l|=l!a_l\ge l!/2^l$.

Take just one word of largest even weight, $l\ge(h-1)n-1$. Its denominator $\prod_i s_i!$ is at most $((h-1)!)^n$. The logarithm of its squared amplitude before normalization is at least $2\log(l!)-O(n)$. By Stirling's formula,
\[
 \log Z\ge 2(h-1)n\log n-O(n).
\]
This attains the coefficient in Eq.~(\ref{eq:par}).

\subsection{How often must we use feedback?}\label{app:rounds}

Suppose we can send $m$ probes at once and use their joint output to prepare the next $m$. One round is then a single use of one of the channels $\mathcal N^{\otimes m},\mathcal M^{\otimes m}$. To apply Theorem~\ref{thm:classification} we need the height of this pair.

\topic{Combining two pairs}
Take two pairs with input spaces $H_0,K_0$ and successive subspaces $H_i,K_j$ as in Eq.~(\ref{eq:chain}). The same hypothesis selects the first channel of both pairs or the second of both. The subspaces $F_r$ of the parallel pair satisfy
\[
 F_r=\sum_{i+j=r} H_i\otimes K_j .
\]
Thus two pairs of finite heights $h_1,h_2$ have joint height $h_1+h_2-1$. If either height is infinite, so is the joint height.

The formula holds at $r=0$. Assume it holds at $r$. On each rectangle $H_i\otimes K_j$ in the sum, the two restricted Kraus spans are tensor products. Their intersection is $\D_i\otimes\D'_j$, where the prime denotes the second pair. Indeed, in each factor start with a basis of the intersection and extend it separately to bases of the two spans. Their union is a basis of the sum. In the product basis, a term belongs to both spans precisely when both its factors do.

Thus every common restriction on $F_r$ kills both $H_{i+1}\otimes K_j$ and $H_i\otimes K_{j+1}$. This puts the proposed next sum in $F_{r+1}$. What remains of the rectangle is
\[
 (H_i\ominus H_{i+1})\otimes(K_j\ominus K_{j+1}).
\]
These pieces are mutually orthogonal and perpendicular to the next sum. We can test them one at a time. Choose $D\in\D_i$ and lift it to two operators agreeing on $H_i$. Do the same for $D'\in\D'_j$. The two products agree on the chosen rectangle. On every other rectangle of total index $r$ one index is larger, so both products vanish. On the displayed piece the family $D\otimes D'$ has trivial joint kernel. Indeed, summing $(D\otimes D')^\dagger(D\otimes D')$ over two bases gives a tensor product of two positive definite operators there. This proves the reverse inclusion. The last nonzero rectangle gives the height.

\topic{Equal batches}
Assume $I\notin\sS$ and $2\le h<\infty$. For $m$ copies the height is $b_m=1+m(h-1)$. The space of products in Theorem~\ref{thm:classification} becomes $\sS^{\otimes m}$. It excludes $I^{\otimes m}$, as we see by applying in the first slot a linear functional that vanishes on $\sS$ and takes value one at $I$. For $k$ batches of fixed width $m$, Theorem~\ref{thm:classification} gives the optimal error as $k\to\infty$,
\[
 -\log P^{(m)}_k=\Lambda_m b_m^k+O_m(k),\qquad \Lambda_m>0 .
\]
One qubit between batches suffices. The base per call is $b_m^{1/m}$.

\topic{Choosing when to use feedback}
Now allow at most $n$ calls and at most $k$ nonempty batches on every branch, $1\le k\le n$. We may entangle all the probes in a batch, keep any quantum memory and choose the next batch size from the earlier classical readings. Let $P_{n,k}$ be the infimum error. If $k/n\to\alpha>0$, put $q=\lfloor1/\alpha\rfloor$ and $\theta=1/\alpha-q$. Then
\[
 \lim_{n\to\infty}\frac{\log(-\log P_{n,k})}{n}
 =\alpha\big[(1-\theta)\log b_q+\theta\log b_{q+1}\big].
\]
For $k=o(n)$ the limit is zero. Thus to keep the rate per call positive, the number of batches must grow at least linearly with $n$. We show that fixing nearly equal batches in advance attains the rate.

\topic{Attaining the rate}
For $\alpha>0$ these widths stay bounded. Work backwards with Alice's qubit as in Appendix~\ref{app:comparison}. Start at overlap zero and write $X$ for minus the logarithm of the gap to one. Using just one call per batch increases $X$ by at least a fixed positive amount. Once $X$ is large, Eq.~(\ref{eq:power}) applied to a batch of width $m$ gives $X'\ge b_m X-C$ with one constant for the finitely many widths. Since $b_m\ge2$, each step now multiplies $X-C$ by at least $b_m$. Only boundedly many batches were needed to reach $X>2C$. Starting the actual test with the normalized sum of the hints therefore gives $-\log P\ge c\prod_i b_{m_i}$, where $m_i$ are the batch sizes.

\topic{Why more memory cannot improve the rate}
The difficulty is that the widths in a competing strategy can grow with $n$. We need a bound that holds for every width at once.

At any stage let $u,v$ be the two possible vectors, with the probabilities of reaching that stage included in their squared lengths. Let $E$ be the sum of the two remaining error weights. We work backwards, keeping a number $s$ for which
\[
 \|u-v\|^2+2E\ge s(\|u\|^2+\|v\|^2).
\]
At the final decision $s=1/4$ works. Indeed, split $u$ over the two decisions. Its wrong component contributes to $E$. Its other component differs from the wrong component of $v$ by at most $\|u-v\|$. Hence $\|u\|^2\le 2E+2\|u-v\|^2$, and likewise for $v$.

Common controls preserve the bound by isometric dilation. When a reading determines the next batch size, take the smallest $s$ allowed by the remaining budget and sum over the readings. The squared lengths and squared distances add by completeness of the measurement. This also covers an early decision.

Suppose the bound holds after a batch of $m$ calls. Take the two lists $U,V$ in Eq.~(\ref{eq:parallelstep}) with $w=\gamma\sqrt{s}/m$. Write $U_m=U^{\otimes m}$ and similarly for $V_m$. For small fixed $\gamma$ both lists stretch every vector by at least $(cw^{h-1})^m$. By Appendix~\ref{app:parallel},
\[
 \|(U_m-V_m)u\|\le[(1+Cw)^m-1]\|U_m u\|
 \le \tfrac12\sqrt s\,\|U_m u\|.
\]
Here $e^{C\gamma}-1\le1/2$ suffices by convexity. Apply the bound to the paired rows and sum. Their error weights contribute at most the total $E$ before the batch. Since $V_m$ is a contraction,
\begin{align*}
 s(\|U_m u\|^2+\|V_m v\|^2)
 &\le \|U_m u-V_m v\|^2+2E\\
 &\le \tfrac s2\|U_m u\|^2+2\|u-v\|^2+2E .
\end{align*}
Moving the first term to the left shows that before this batch we can take
\[
 s'=\tfrac s4(cw^{h-1})^{2m}.
\]
Thus $-\log s'\le b_m(-\log s)+O(m\log(m+1))$. To absorb the last term, add $C_0\log(n+1)$ to both negative logarithms. Since $b_m-1=m(h-1)$, for large enough $C_0$ the resulting quantity grows by at most a factor $b_m$ per batch.

At the common initial unit vector $2P=E\ge s$. Taking the worst allowed sequence of widths gives
\[
 -\log P_{n,k}\le C\log(n+1)\max\prod_i b_{m_i}.
\]
Splitting any batch increases the product. Moving one call from a larger batch to a smaller one also increases it whenever their widths differ by at least two. Hence the maximum uses $k$ batches of widths $\lfloor n/k\rfloor$ and $\lceil n/k\rceil$. Taking logarithms gives the stated limit, with the two formulas agreeing at each reciprocal integer. For $k=o(n)$ the logarithm of the product is at most $k\log(1+(h-1)n/k)=o(n)$.

\subsection{What do the individual subspaces measure?}\label{app:signal}

With a suitable hint from Alice we can prepare two prescribed pure states exactly (Appendix~\ref{app:comparison}). Suppose we start with no hint and have a single call. How accurately can we prepare two qubit states $a,b$ of overlap $1-\delta$? If the actual outputs are $\omega_0,\omega_1$, count the two probabilities of failing the respective target projections,
\[
 E=2-\bra a\omega_0\ket a-\bra b\omega_1\ket b .
\]
Always returning the bisector gives $E=\delta$. To gain a power of $\delta$, the probe must approach the next subspace of Eq.~(\ref{eq:chain}).

More precisely, the possible limits of the input marginal $\rho_\delta$ with $E=O(\delta^{j+1})$ are exactly the states supported on $H_j$. At finite height the minimum loss is thus $\Theta(\delta^h)$, even when $I\in\sS$.

\topic{Where the probe must lie}
Write $P_j$ for the projection onto $H_j$ and $p_j=\tr[(I-P_j)\rho_\delta]$. We claim
\[
 p_j\le C_j E/\delta^j\qquad (j\ge1).
\]
Purify the input to $u$ and keep the systems discarded by the decoder, making it an isometry. For fixed $A\in\A,B\in\B$ the failure amplitudes on the decoded $Au,Bu$ are each at most a constant times $\sqrt E$. Indeed, expand the operators in their Kraus lists and apply Cauchy--Schwarz.

The two failure projections sum to at least $\delta I$. Apply both to the decoded $Au$. For the second, its amplitude on the decoded $Bu$ differs by at most $\|(A-B)u\|$. Thus
\[
 \delta\|Au\|^2\le C_{A,B}E+2\|(A-B)u\|^2 .
\]
As in Appendix~\ref{app:power}, choose lifts of a basis of $\D_j$ agreeing on $H_j$. The last term is $O(p_j)$. Replacing $u$ by $P_j u$ on the left costs at most a constant factor and an additive $O(p_j)$. Summing over the basis bounds $\delta(p_{j+1}-p_j)$ by $C(E+p_j)$, since the sum of $D^\dagger D$ is positive definite on $H_j\ominus H_{j+1}$ whenever this layer is nonzero. Iterate from $p_0=0$. At finite height $p_h=1$, which gives the lower bound on $E$.

\topic{Approaching any state on the subspace}
For $j=0$ the bisector suffices. For $j\ge1$ stop the construction of Appendix~\ref{app:power} at level $j$ and take $\Omega_j$ to be any purification of the desired state. The estimate $a_i\le C b_{i-1}$ there needs full Schmidt rank only at the preceding level. Thus the same argument with $w_0=q^j$ and $w_i=(1-q)q^{j-i}$ for $1\le i\le j$ gives two probes of overlap $1-q^{j+1}$ whose output supports have overlap at most $1-cq$.

Take $q=\delta/c$. The decoder in Appendix~\ref{app:comparison} would give both targets exactly on this pair of probes. Use the first probe in both cases. Only the second target can fail, with probability at most $1-(1-q^{j+1})^2$. The input marginal gives weight $1-q$ to the requested state, so approaches it within trace distance $O(\delta)$. Fixing a pure marginal exactly would forbid the small components on the earlier levels.

\section{Where the detector stores its information}\label{app:spin}

After one call we can read the qubit and make a good guess. After we use it to prepare the second probe, everything left in our hands may tell us nothing. Why would a good experiment do this? We will follow the part of the state that changes sign when the order of the reports is reversed. This will give us both the minimum error and the cost of keeping a record.

\subsection{What does the detector measure?}\label{app:qutrit}

\topic{From two spins to three levels}
The detector chooses privately which spin to measure along $\mathsf{Z}$ and which along $\mathsf{X}$. Swapping the spins leaves a triplet state unchanged and reverses the sign of the singlet. Averaging the two assignments therefore cancels the interference between the singlet and the triplet, even if the spins are entangled with a reference.

To see what remains, use the Bell states $\Phi^\pm=(\ket{00}\pm\ket{11})/\sqrt2$ and $\Psi^\pm=(\ket{01}\pm\ket{10})/\sqrt2$. Choose the triplet basis
\[
 c=\Phi^+,\quad b=(\Phi^--\Psi^+)/\sqrt2,\quad
 a=(\Phi^-+\Psi^+)/\sqrt2 .
\]
For the circuit in Fig.~\ref{fig:detector}, these are the first three columns of $G=(R\otimes R)\,\mathrm{CNOT}_{1\to2}(H\otimes Z)$ with $R=R_y(\pi/4)$ and Hadamard gate $H$. The last is $-\Psi^-$. Measuring the second port along $\mathsf{X}$ amounts to another $H$ before reading both ports along $\mathsf{Z}$. In the order $++,+-,-+,--$ the amplitudes are
\[
 (I\otimes H)G=\frac12\begin{pmatrix}
 1&0&\sqrt2&-1\\ 1&\sqrt2&0&1\\
 1&-\sqrt2&0&1\\ -1&0&\sqrt2&1
 \end{pmatrix}.
\]
The first and last columns give the same four probabilities. Since their interference has already vanished, we may first project onto triplet or singlet, replace the singlet by $c$, and forget which occurred. Conversely, we can send any state of the three levels by encoding it in the triplet. Reading the three columns gives Eq.~(\ref{eq:rows}) up to an irrelevant phase on a row. Reversing the reports interchanges the middle rows.

\topic{Following the reference qubit}
Write $A$ for equal signs and $B$ for opposite signs. The first sign printed is $j$. The unknown setting is $\sigma=+1$ if the $\mathsf{Z}$ result comes first and $\sigma=-1$ otherwise.

It helps to let the detector return the letter and a qubit. For an input $\ket c u_c+\ket b u_b+\ket a u_a$, the $u$'s are vectors in any reference we kept. The two possible outputs, before normalization, are
\begin{equation}\label{eq:instrument}
 \begin{aligned}
 A&:\quad\sqrt r\ket0 u_c+\ket1 u_a,\\
 B&:\quad\ket0 u_b+\sigma\sqrt t\ket1 u_c .
 \end{aligned}
\end{equation}
Here $r$ is the probability of agreement on level $c$ and $t=1-r$. For the spins $r=t=1/2$. The same argument works for $0<r<1$ if we replace the two factors $1/\sqrt2$ inside the numerators of Eq.~(\ref{eq:rows}) by $\sqrt r$ and $\sqrt t$, respectively.

Why can we use this description for an arbitrary experiment? Measuring the returned qubit along $\mathsf{X}$ gives the original sign $j$, including the correct state of the reference. On $B$ the vectors differ only by an overall phase $j\sigma$.

Conversely, before sending the probe into the original detector, attach a qubit in $\ket0$ to level $c$ and in $\ket1$ to levels $a,b$, preserving superpositions. For example, after $B_j$ this qubit and the reference have state proportional to
\[
 \sqrt t\ket0 u_c+j\sigma\ket1 u_b .
\]
Multiply the $\ket1$ amplitude by $j$ and exchange the two levels. This gives the $B$ line of Eq.~(\ref{eq:instrument}) up to phase. On $A$ multiply the $\ket1$ amplitude by $j$ and leave the levels in place. Both signs give the same corrected state, so we can drop the sign after correction. All these operations occur within one call.

\topic{Connection with a three-level channel}
For two fixed orthogonal directions, the channel in Ref.~\cite{goldin} has Kraus operators
\[
 A=\ket1\bra0/\sqrt2+\ket0\bra2,\qquad
 B_\sigma=\sigma\ket2\bra0/\sqrt2+\ket0\bra1 .
\]
Identify $(c,b,a)$ with $(0,1,2)$. This device does not announce which operator acted. We can find out without disturbing the two amplitudes we need. Before the call copy the basis label coherently to a reference, $\ket i\mapsto\ket{i,i}$. Afterwards the output and reference occupy one of two orthogonal spaces,
\[
 \begin{array}{c|cc}
      &\text{qubit level }0&\text{qubit level }1\\ \hline
 A&\ket{1,0}&\ket{0,2}\\
 B&\ket{0,1}&\ket{2,0}
 \end{array}
\]
Measure which row and keep the superposition within that row. This gives Eq.~(\ref{eq:instrument}). In reverse, embed the qubit in the indicated output levels for each letter and discard the letter. Either device can thus replace the other inside a larger experiment. The function $g$, the errors and the storage requirements between calls are unchanged.

We can now check the two conditions of Theorem~\ref{thm:classification}. The operators $A,B_+,B_-$ are linearly independent, so only multiples of $A$ are common. Its kernel is the line $\ket1$. On that line the two $B$'s agree and are nonzero, leaving no further kernel. Thus $h=2$. Of the four cross products only $A^\dagger A$ and $B_+^\dagger B_-$ have nonzero diagonals. They are $(1/2,0,1)$ and $(-1/2,1,0)$. Matching the last two entries of $I$ would force both coefficients to be one, giving zero in the first entry. Thus $I\notin\sS$.

\subsection{Where does the squaring come from?}\label{app:squaring}

\topic{How a disagreement fixes the answer}
Start the memory in $\ket0$ and use the encoding in Eq.~(\ref{eq:encode}). For incoming amplitudes $(\alpha,\beta)$, Eq.~(\ref{eq:instrument}) gives the corrected pair
\[
 \begin{array}{c|cc}
 &\ket0&\ket1\\ \hline
 A&\alpha\sqrt r\cos\theta&\beta\\
 B&\alpha\sin\theta&\sigma\alpha\sqrt t\cos\theta
 \end{array}
\]
On $B$ the old ratio of the two amplitudes disappears. The new ratio of the second to the first is $\sigma\sqrt t\cot\theta$. So only the \emph{last} disagreement matters.

Fix the angles for the last $\ell$ calls. Let $Z_\ell$ be the chance of all agreements in this $\ell$-call protocol starting in $\ket0$. The $A$ row shows that these agreements leave the second amplitude alone and multiply the first by $\sqrt{Z_\ell}$. Now add one call at the front. If this is the last $B$, we want the ratio at the end to be $\sigma$, so we can read the answer along $\mathsf{X}$. We therefore choose $\sqrt t\cot\theta=\sqrt{Z_\ell}$. If the new call gives $A$ instead, the all-agreement probability acquires a factor $r\cos^2\theta$. Hence
\[
 \cos^2\theta=\frac{Z_\ell}{t+Z_\ell},\qquad
 Z_{\ell+1}=\frac{rZ_\ell^2}{t+Z_\ell},\qquad Z_0=1 .
\]
For the spins, $1+1/Z_{\ell+1}=(1+1/Z_\ell)^2$. Only the all-$A$ record leaves us guessing. This proves Eq.~(\ref{eq:square}).

\topic{The part that changes sign}
We can see the same squaring in $g$. The following description will also let us optimize over all experiments. Write the two possible pure states as
\[
 U=X+Y,\qquad V=X-Y,\qquad
 x=\|X\|^2,\quad y=\|Y\|^2 .
\]
Thus $X$ is the part common to both settings and $Y$ the part that changes sign. They need not be orthogonal. Adding and subtracting squared lengths gives
\[
 x+y=\tfrac12(\|U\|^2+\|V\|^2),\quad
 x-y=\operatorname{Re}\langle U|V\rangle .
\]
For unit inputs with phases aligned, the overlap deficit is $2y$.

Split $x$ and $y$ among the three input levels. For instance, $x_c$ is the squared length of the component of $X$ at $c$. The output weights are
\begin{equation}\label{eq:weights}
 \begin{array}{c|cc}
 &\text{common}&\text{changing}\\ \hline
 A& r x_c+x_a&r y_c+y_a\\
 B& x_b+t y_c&y_b+t x_c
 \end{array}
\end{equation}
Indeed the factor $\sigma$ in Eq.~(\ref{eq:instrument}) interchanges the roles of $X_c$ and $Y_c$ on $B$. All other components keep their roles. Within each row the two input levels go to orthogonal qubit levels, so their weights add.

\topic{The input overlap}
Set $r=t=1/2$. What does it take to have output overlap at most $s$? In either row, Eq.~(\ref{eq:gram}) requires the difference of its two weights to be at most $s$ times their sum. Thus at least a fraction $d=(1-s)/2$ of the row's weight must be in its changing part.

Let $\pi_A$ be the sum of the two weights in the first row, the mean probability of agreement. Write $y_A,y_B$ for the two entries in the last column. There is no interchange on $A$, so
\[
 y\ge y_A\ge d\pi_A .
\]
Summing the last column gives a second constraint. The only gain in changing weight can come from $x_c/2$. This is also part of the common weight $\pi_A-y_A$ on $A$. Hence
\[
 d\le y_A+y_B\le y+x_c/2\le y+(1-d)\pi_A .
\]
If $\pi_A\ge d$, the first inequality gives $y\ge d^2$. If $\pi_A\le d$, the second gives $y\ge d-(1-d)d=d^2$.

Both are tight. Put common amplitudes $\sqrt{2d(1-d)}$ on $c$ and $1-d$ on $b$, and a changing amplitude $d$ on $a$. The weights sum to one. Each row now has changing fraction $d$ in a qubit level orthogonal to its common part. Its normalized overlap is $1-2d=s$. Different letters are orthogonal, so Eq.~(\ref{eq:angle}) follows for their superpositions by Cauchy--Schwarz. Zero rows can be omitted. Thus
\[
 g(s)=1-2d^2=1-\tfrac12(1-s)^2 .
\]
Each call squares half the remaining gap, $(1-c_{n+1})/2=[(1-c_n)/2]^2$. Starting at $c_0=0$ gives $1-c_n=2^{1-2^n}$ and $L=\log 2$.

\subsection{How small can the error be?}\label{app:optimum}

With two calls the protocol in Appendix~\ref{app:squaring} has error $1/30$, or $3.3333\%$. The optimum is $2.6003\%$. We gain by accepting a little uncertainty after a disagreement in exchange for better performance on the other records.

We need a lower bound for arbitrary controls and a choice of angles that attains it. We will derive both from the same table, Eq.~(\ref{eq:weights}). The cost of keeping a backup will come from the three terms that vanish at equality.

\topic{Start at the final decision}
Continue to use $X\pm Y$ for the two possible states and $x,y$ for the squared lengths of their common and changing parts. Condition on the letters already observed. We keep the states unnormalized, so the probability of this history is included in the calculation. Retain all auxiliary systems as in Appendix~\ref{app:comparison}. A device that stops early can always ignore further outputs.

Let $E$ be the sum of the two error probabilities, with the history weights included. With no calls left, write $F$ for the measurement effect that guesses the plus setting. The sum of the errors is
\[
 E=x+y-2\operatorname{Re}\langle X|(2F-I)Y\rangle .
\]
Indeed the wrong effects are $I-F$ on $X+Y$ and $F$ on $X-Y$. Since $2F-I$ has eigenvalues between $-1$ and $1$,
\[
 E\ge x+y-2\sqrt{xy}=(\sqrt x-\sqrt y)^2 .
\]
For a qubit $\sqrt x\ket0+\sigma\sqrt y\ket1$ an $\mathsf{X}$ measurement attains equality.

\topic{Adding errors from different records}
After another call we have to add the errors from the two possible letters. A bound linear in $x,y$ adds even when the probabilities of the letters differ between settings. For any $0\le s<1$, write
\begin{align*}
 (\sqrt x-\sqrt y)^2
 &=s x-\frac{s}{1-s}y\\
 &\quad+\left(\sqrt{(1-s)x}-\sqrt{y/(1-s)}\right)^2 .
\end{align*}
Dropping the square gives a line that touches the error curve at $y/x=(1-s)^2$.

With $m$ calls left we will construct lines of the form
\begin{equation}\label{eq:detline}
 E\ge s x-K_m(s)y,\qquad 0\le s<q_m .
\end{equation}
We have just found $K_0(s)=s/(1-s)$ and $q_0=1$. Why care where the interval ends? At the start the two states coincide, so $x=1$, $y=0$ and $E=2P$. Taking $s$ up to $q_m$ then gives $2P_m\ge q_m$. We will show that $q_m$ is attainable.

\topic{One more call}
Suppose we know the lines with $m-1$ calls left and abbreviate $K_{m-1}$ to $K$. We can choose a different line after each letter. Use parameter $s_A$ after $A$ and $s_B$ after $B$. For instance, a unit of common weight on $c$ remains common with weight $r$ on $A$, but changes sign with weight $t$ on $B$. Its coefficient in the sum of the two bounds is therefore $rs_A-tK(s_B)$. Applying the same rule to the other five weights gives
\[
 \begin{array}{c|ccc}
    &c&b&a\\ \hline
 x& r s_A-tK(s_B)&s_B&s_A\\
 y& -rK(s_A)+t s_B&-K(s_B)&-K(s_A)
 \end{array}
\]
The encoding in Eq.~(\ref{eq:encode}) puts the common part on $c,b$ and the changing part on $a$. We want equality for these three entries. To make both common coefficients equal to $s$ we must set
\begin{equation}\label{eq:choose}
 s_B=s,\qquad s_A=\frac{s+tK(s)}{r}.
\end{equation}
The changing coefficient on $a$ is then $-K(s_A)$, so put $K_m(s)=K(s_A)$.

As $s$ increases, $s_A$ reaches the end of its allowed interval first. Thus $q_m$ solves $s_A=q_{m-1}$. For example, on the first step the equation is
\[
 q_1+t\,q_1/(1-q_1)=r ,
\]
which gives $q_1=1-\sqrt t$. At each step there is exactly one solution. Indeed $K_0(s)-s$ increases continuously from zero to infinity. If $K(s)-s$ does so, then $s_A$ increases from zero through $q_{m-1}$, and
\[
 K_m(s)-s=[K(s_A)-s_A]+(s_A-s)
\]
again increases from zero to infinity as $s$ approaches the new endpoint.

\topic{What the unused entries cost}
To prove the bound for every probe we still have to check the other three entries. Write $\Delta=s_A-s=t[s+K(s)]/r$. The excess above the desired coefficient is
\[
 \begin{array}{c|c}
 \text{weight}&\text{excess}\\ \hline
 x_a&\Delta\\
 y_b&K(s_A)-K(s)\\
 y_c&t[K(s_A)+s]
 \end{array}
\]
The second excess is at least $\Delta$ because $K(s)-s$ is nondecreasing. Substituting $K(s_A)\ge K(s)+\Delta$ into the third gives at least $t[K(s)+\Delta+s]=\Delta$. Thus every probe satisfies Eq.~(\ref{eq:detline}). In fact the bound includes an extra term
\begin{equation}\label{eq:extra}
 \Delta(x_a+y_b+y_c),\qquad \Delta\ge 2ts/r .
\end{equation}

\topic{Choosing the angles for equality}
The angle depends on the previous readings and the number of calls left. We already know where to put the two parts. We need to choose their relative sizes so that both letters leave a qubit on which the next bound is tight. Denote the required incoming ratio $y/x$ by $w_m(s)$. At the final measurement the square we dropped gives $w_0(s)=(1-s)^2$.

Let $p_c,p_b,p_a$ be the three probe weights in Eq.~(\ref{eq:encode}). On agreement the corrected amplitudes are $(\sqrt{rp_c},\sigma\sqrt{p_a})$, and on disagreement they are $(\sqrt{p_b},\sigma\sqrt{tp_c})$. Hence we need
\[
 \frac{p_a}{rp_c}=w_{m-1}(s_A),\qquad
 \frac{tp_c}{p_b}=w_{m-1}(s).
\]
Choose $p_c=1$ provisionally, solve for $p_a,p_b$ and normalize the three weights. Then
\[
 \cos^2\theta=\frac{p_c}{p_c+p_b},\qquad
 w_m(s)=\frac{p_a}{p_c+p_b}.
\]
Both continuations attain equality by construction, and Eq.~(\ref{eq:extra}) costs nothing.

These ratios are positive inside the interval and zero at its endpoint. Indeed, at $s=q_m$ only $s_A$ reaches $q_{m-1}$, so $p_a=0$ and the incoming qubit is exactly $\ket0$. On $A$ use the previous endpoint strategy, and on $B$ the interior strategy. Their total error sum is
\[
 rp_c q_{m-1}+s p_b-tp_c K(s)=s ,
\]
by Eq.~(\ref{eq:choose}) and $p_c+p_b=1$. This evaluates the endpoint without ever multiplying a divergent $K$ by zero. The upper and lower bounds agree, giving $2P_m=q_m$.

\subsection{Why does losing one sign erase the evidence?}\label{app:readout}

Many strategies might attain the same minimum. How can we say what \emph{every} one of them must do? The key is the extra error in Eq.~(\ref{eq:extra}). If this term vanishes, the two possible states just before the call differ only by a sign on level $a$. We first look at what this sign does to the actual measurement.

For the spin detector, $r=t=1/2$. Immediately before call $k$, give an observer everything except the probe about to enter the detector. Include every reference, classical record and random key. Let $(1+D_k)/2$ be the observer's best probability of identifying the setting. For any $n$-call strategy with error $P$, we find
\begin{equation}\label{eq:penalty}
 \frac{P}{P_n}\ \ge\ 1+\sum_{k=1}^n\big(1-\sqrt{1-D_k^2}\big).
\end{equation}
At the optimum every $D_k$ vanishes. In the usual information--disturbance tradeoff one asks how much a measurement changes a state~\cite{trade}. Here even a record that nobody reads has a cost if it could reveal the setting. The probe together with the memory can still carry information. The constraint applies precisely when the next probe is ready.

\topic{Reversing the reports by flipping a sign}
Let $J$ leave $c,b$ alone and change the sign of $a$. Here the detector reports the letter and the first sign $j$. Withholding $j$ means releasing only the letter, so neither raw spin sign is available. The physical rows in Eq.~(\ref{eq:rows}) satisfy
\[
 A_j J=A_{-j},\qquad B_{+,j}J=B_{-,-j}.
\]
Thus giving the plus detector input $JV$ is equivalent to giving the minus detector input $V$ and flipping the reported $j$. The letter stays the same. The identities hold on any reference and for general $r,t$.

Compare two experiments just after call $k$, before anyone uses the sign. In the first, use the plus setting. In the second, use the minus setting and flip this one sign. Let $C_k$ be the trace distance of the two resulting states, including the letter, the sign, all earlier records, all keys and all surviving quantum systems. In other words, if the two states are $\rho,\sigma$ then $C_k=\|\rho-\sigma\|_1/2$, and the best observer can tell the experiments apart with probability $(1+C_k)/2$.

Ignoring both readings leaves just the state outside the prepared probe. A measurement on the probe with its outcome discarded cannot change this state. Thus $C_k\ge D_k$ for the distance defined above. We will prove the stronger inequality
\begin{equation}\label{eq:strong}
 \frac{P}{P_n}\ge 1+\frac tr\sum_{k=1}^n
                     \big(1-\sqrt{1-C_k^2}\big).
\end{equation}

\topic{How much a difference costs}
Recall that the two possible inputs are $U=X+Y$ and $V=X-Y$. Subtract $JV$ from $U$. On $a$ we are left with twice the common part. On $b,c$ we are left with twice the changing part. These are exactly the three weights that incurred extra error,
\[
 x_a+y_b+y_c=\tfrac14\|U-JV\|^2 .
\]
This identity explains why that particular sign flip appears.

Start the bound in Eq.~(\ref{eq:detline}) at any $0<s<q_n$. Equation~(\ref{eq:choose}) only increases the parameter or leaves it unchanged as we follow the letters. Each extra term in Eq.~(\ref{eq:extra}) therefore has coefficient at least $2ts/r$. At each call the bound for the remaining test includes its own extra terms. Substituting these bounds successively adds the costs over all calls.

For a fixed call $k$ put the unnormalized states for the different histories into separate, orthogonal registers. Call the resulting unit vectors $U_k,V_k$. Their squared difference after applying $J$ to the second vector is the sum of the squared differences over the histories. Consequently
\[
 2P\ge s+\frac{ts}{2r}\sum_k\|U_k-JV_k\|^2 .
\]
We may keep extra registers for this calculation even when the experimenter discards them. For continuous records one replaces sums by integrals. More explicitly, if $T_z$ are the operators for a recorded outcome $z$, with any further Kraus index included, the state is the vector-valued function $z\mapsto T_z u$. Its squared norm is $\int\|T_z u\|^2\,dz=\|u\|^2$, using the measure of the instrument. Later controls act separately at each record.

The two states compared in $C_k$ are obtained from $U_k$ and $JV_k$ by the \emph{same} operation. Apply the plus detector and discard the auxiliary registers that are absent in the actual experiment. This includes forgetting the singlet or triplet label if the physical input had four levels. No such operation can improve the probability of distinguishing two states, since we could include it in the measurement. The trace distance of two pure states therefore gives
\[
 C_k\le\sqrt{1-|\langle U_k|JV_k\rangle|^2}.
\]
It follows that $\|U_k-JV_k\|^2\ge2(1-\sqrt{1-C_k^2})$. Taking $s$ up to $q_n=2P_n$ proves Eq.~(\ref{eq:strong}). With $r=t$ and $D_k\le C_k$ this proves Eq.~(\ref{eq:penalty}). A useful guess stored in a classical record remains available at every subsequent call. Each of those calls contributes to the penalty.

\topic{If the sign is lost}
At the optimum every $C_k$ must be zero. The states are then identical after flipping $j$ in just one experiment. Summing over $j$ removes even that difference. This is a statement about the full joint state, allowing an arbitrary measurement on the remaining systems together.

We could prepare this common state locally without seeing the detector. A recovery procedure that did better than $P_{n-k}$ would therefore give a better test with only $n-k$ calls. Starting again attains the bound. When loss is announced before the sign can be copied or used, the minimum recovery error is therefore
\begin{equation}\label{eq:restart}
 P_{n-k} .
\end{equation}

Two variants follow directly. If $P\le(1+\epsilon)P_n$, the last term of Eq.~(\ref{eq:strong}) gives $C_n\le\sqrt{2r\epsilon/t}$. The guessing bias on loss is at most $C_n$, since ignoring the sign can only reduce the distance. If instead the sign of an intact optimum is flipped secretly with probability $p\le1/2$, the two final states become opposite mixtures of the original pair. Their difference is multiplied by $1-2p$. Even the best new decoder therefore has error $p+(1-2p)P_n$.

\topic{Reading the qubit}
For the strategy in Appendix~\ref{app:optimum}, before the last correction the two possible letters leave the tagged qubit in the unnormalized states
\[
 A_j:\ \frac1{\sqrt2}\binom{\sqrt{rp_c}}{j\sigma\sqrt{p_a}},
 \qquad
 B_j:\ \frac1{\sqrt2}\binom{\sqrt{tp_c}}{j\sigma\sqrt{p_b}} .
\]
Their squared lengths do not depend on $\sigma$. The same holds at each step conditional on the preceding record. Multiplying these probabilities shows that the entire printout has the same law for both settings. Summing over $j$ also cancels the off-diagonal entries of the qubit state. Yet multiplying the $\mathsf{X}$ reading by $j$ gives the optimal decision.

We can even omit the last tag in Eq.~(\ref{eq:encode}). The two amplitudes then add before squaring, and $j$ itself has the decision probabilities just obtained. The loss result still holds. No random key is needed. In fact, applying a random Pauli operation and keeping the key preserves the joint trace distance, since each operation can be undone using that key. Deleting a record after it has already controlled the next operation has no such implication.

\subsection{What does a backup answer cost?}\label{app:finite}

\begin{figure}[t]
\includegraphics[width=\columnwidth]{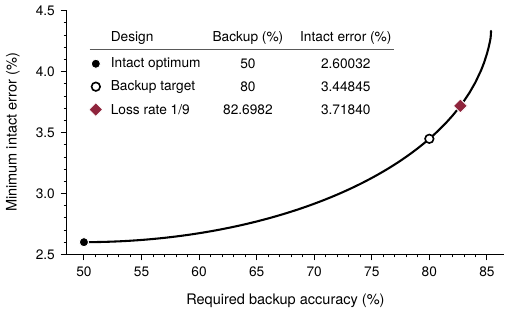}
\caption{\textbf{The price of a backup answer.} The curve gives the smallest two-call error compatible with a prescribed guessing probability outside the prepared second probe. The same curve applies to recovery if the last sign is withheld. The diamond marks the design minimizing average error when that happens independently on one trial in nine. The curve is calculated from the optimization in Appendix~\ref{app:finite}. Symbols mark theoretical predictions.}\label{fig:frontier}
\end{figure}

For the two-call experiment in Fig.~\ref{fig:frontier}, we need to optimize two decisions at once. How well can we identify the setting after the final reading? How well could we have done with everything outside the second probe, just before sending it in?

We use the bias, twice the success probability minus one. A fair guess has bias zero and a certain answer has bias one. A record of probability $p$ with conditional bias $b$ contributes $pb$ to the total.

\topic{Two calls without a backup}
Take $r=t=1/2$. Choose the first angle $v$ and the second angle $45^\circ$ on $A$ or $w$ on $B$. A corrected qubit with real amplitudes $(\alpha,\sigma\beta)$ contributes $2\alpha\beta$ to the bias of an $\mathsf{X}$ measurement. This already includes the probability of its record, since we have not normalized the qubit.

Use the amplitude table in Appendix~\ref{app:squaring} twice. After a first $A$, the remaining state is proportional to $\ket0$, so its contribution is the chance of that $A$ times the best one-call bias $1/\sqrt2$. After a first $B$, the two continuations give the other two terms,
\[
 \begin{array}{c|c}
 \text{record}&\text{contribution to }1-2P\\ \hline
 A\text{ then either letter}&\cos^2 v/(2\sqrt2)\\
 BA&\cos w\sin(2v)/2\\
 BB&\sin(2w)\sin^2 v/\sqrt2
 \end{array}
\]
At $v=56^\circ,w=37^\circ$ their sum gives $P\simeq0.02601696$. Before the second encoding, measuring the first qubit along $\mathsf{X}$ succeeds with probability $(1+\sqrt t\sin(2v))/2\simeq0.82781$. Afterwards the two amplitudes occupy orthogonal probe levels. Tracing out the probe therefore leaves the same diagonal state for either setting.

The angles $56.0111^\circ,36.7192^\circ$ give the upper bound below. For the lower bound, start at $s=0.052006458$ in Eq.~(\ref{eq:choose}) with $K=K_1$. The resulting $s_A$ is below $q_1$, so $2P_2\ge s$. Together,
\[
 0.026003229\le P_2<0.026003230 .
\]

\topic{A bound for classical storage}
In one call only $B$ contributes any bias. For input weights $p_b,p_c$ on levels $b,c$, the common and changing weights on $B$ are $p_b,tp_c$. Appendix~\ref{app:optimum} therefore bounds the bias by $2\sqrt{tp_bp_c}\le\sqrt t$, attained with equal weights. Thus $P_1=(1-\sqrt t)/2$.

If only a classical record survives the first call, the last experiment starts with posterior probabilities $\pi,1-\pi$. For any last-call test with conditional errors $\alpha,\beta$,
\[
 \pi\alpha+(1-\pi)\beta\ge
 \min(\pi,1-\pi)(\alpha+\beta)
 \ge 2P_1\min(\pi,1-\pi).
\]
The average of the smaller posterior probability is the error if we stop and guess from the first record. This is at least $P_1$, so $P\ge 2P_1^2>4.289\%$. For two parallel calls, even with entanglement, the bound is $4.356\%$ (Appendix~\ref{app:batches}).

\topic{Keeping a guess outside the second probe}
We now derive the curve, allowing general $r,t$. Let $d$ be the required backup bias. We will need just the six weights in Eq.~(\ref{eq:weights}), evaluated after a first $B$ and just before the second call.

The first probe has weights $z,u,w$ on $c,b,a$. On $A$ the two possible states coincide. This branch gives no backup bias and contributes at most $(rz+w)\sqrt t$ to the final bias. On $B$ the two qubit levels carry common and changing parts of weights $u$ and $tz$. The next preparation can distribute them across the probe levels in any way consistent with the controls. Keeping all auxiliary systems preserves the totals,
\[
 \sum_l x_l=u,\qquad \sum_l y_l=tz,\qquad l=c,b,a .
\]

What can we learn if the probe is taken away? Tracing it out leaves a mixture of the three pairs $X_l\pm Y_l$. Even if we knew the level $l$, the bias contributed by that pair could be at most $2\sqrt{x_l y_l}$ by the final-decision bound in Appendix~\ref{app:optimum}. Thus
\[
 d\le 2\sum_l\sqrt{x_l y_l}.
\]
For the final answer we can use the returned qubit. Multiply the two weights in each row of Eq.~(\ref{eq:weights}) and take twice the square root. This gives one term for each possible last letter.

We may set the first probe's weight $w$ on $a$ to zero. Transfer that weight to $b$ on the first probe and split it equally between $x_b$ and $x_c$ on the second. The term from $B$ is $2\sqrt{(x_b+ty_c)(y_b+tx_c)}$. It gains at least $w\sqrt t$, exactly what we lose on the first $A$. This follows from
\[
 \sqrt{(a+b)(c+d)}\ge\sqrt{ac}+\sqrt{bd}
\]
by squaring. The backup bound and the term for a final $A$ can only increase.

We have reduced Fig.~\ref{fig:frontier} to a maximization over six nonnegative weights. Set $z=\sum_l y_l/t$ and require $\sum_l x_l+z=1$ and $2\sum_l\sqrt{x_l y_l}\ge d$. For $0\le d\le\sqrt t$ the best final bias is the maximum of
\begin{equation}\label{eq:curve}
 \begin{aligned}
 &rz\sqrt t+2\sqrt{(rx_c+x_a)(ry_c+y_a)}\\
 &\hspace{20mm}{}+2\sqrt{(x_b+ty_c)(y_b+tx_c)} .
 \end{aligned}
\end{equation}
To establish equality we still have to realize these two bias bounds in the same experiment.

\topic{Writing down the backup}
Start with weights $(z,1-z,0)$. On $A$ write down a fair guess and use the best one-call probe. On $B$ the corrected qubit has amplitudes $\sqrt{1-z},\sigma\sqrt{tz}$. Use its two levels to control the preparation of the second probe, giving level $l$ amplitudes proportional to $\sqrt{x_l}$ and $\sqrt{y_l}$ respectively. The two normalization factors cancel the incoming amplitudes in magnitude, leaving
\[
 \sum_l\ket l\big(\sqrt{x_l}\ket0+\sigma\sqrt{y_l}\ket1\big).
\]
Measure the qubit along $\mathsf{X}$ and keep the result $\eta=\pm1$. The unnormalized amplitude of level $l$ is now
\[
 \frac{\sqrt{x_l}+\eta\sigma\sqrt{y_l}}{\sqrt2}.
\]
Subtracting the probabilities for $\eta=-\sigma$ from those for $\eta=\sigma$ gives exactly $2\sum_l\sqrt{x_l y_l}$, the desired backup bias.

Reuse the qubit to tag the probe and correct the reported sign as in Appendix~\ref{app:qutrit}. For either value of $\eta$, each row of Eq.~(\ref{eq:weights}) now has half its original weights and real amplitudes. For example, the last $B$ leaves common and changing vectors
\[
 \frac1{\sqrt2}\binom{\sqrt{x_b}}{\eta\sqrt{t y_c}},
 \qquad
 \frac1{\sqrt2}\binom{\eta\sqrt{y_b}}{\sqrt{t x_c}} .
\]
To attain the bias bound we need $2F-I$ to send the direction of the changing vector to that of the common vector. Both are real. Reflecting about their angle bisector does exactly this. Measure in the basis along that bisector and perpendicular to it, assigning the two results signs $+1$ and $-1$. For opposite directions use a perpendicular bisector. The inner product in Appendix~\ref{app:optimum} is then the product of the lengths. The measurement may depend on the record. Adding the contributions for both values of $\eta$ gives Eq.~(\ref{eq:curve}). Zero weights follow by continuity.

\topic{Checking the curve}
A proposed set of weights proves that a given error is possible. To bound what any other choice could achieve, choose $u,v >0$ and $\mu \geq 0$, and bound $1-2P+\mu d$ from above.

Apply $2\sqrt{ab}\le ua+b/u$ to the first radical in Eq.~(\ref{eq:curve}) and the same inequality with weight $v$ to the second. In the order $c,b,a$ the coefficients of $x_l$ and $y_l$ are now
\[
 L=(ru+t/v,v,u),\qquad R=(r/u+tv,1/v,1/u).
\]
We want to bound the result by $M\sum_l(x_l+y_l/t)=M$. Subtract the upper estimate, including $rz\sqrt t$ and the backup term, from this expression. For each level the difference is a quadratic form in $(\sqrt{x_l},\sqrt{y_l})$. It suffices for each form to be nonnegative. In other words, $1-2P+\mu d\le M$ whenever
\[
 \begin{pmatrix}M-L_l&-\mu\\-\mu&(M-r\sqrt t)/t-R_l\end{pmatrix}
 \succeq0\qquad(l=c,b,a).
\]
Requiring an $80\%$-accurate backup raises the minimum intact error to $3.44845\%$. For the $80\%$ backup in Fig.~\ref{fig:frontier} we have $r=1/2$ and $d=0.6$. Take
\[
 \begin{aligned}
 u&=0.8267310948,&\qquad v&=0.9459623666,\\
 \mu&=0.0821075598,& M&=0.9802955273 .
 \end{aligned}
\]
The diagonal entries and determinant of each matrix are nonnegative. Hence $P\ge(1+\mu d-M)/2$, giving the lower bound below. The upper bound uses the weights supplied in \texttt{check\_readout.py}.
\[
 0.03448450429\le P_{\rm opt}<0.03448450440 .
\]

At the far end of the curve, $d=1/\sqrt2$ and $r=t=1/2$. Equality is required throughout
\[
 d\le 2\sum_l\sqrt{x_ly_l}\le2\sqrt{tz(1-z)}\le\sqrt t.
\]
Hence $z=1/2$ and $y_l=x_l/2$. The first radical is then linear in the $x_l$. Use $v=2\sqrt2/3$ on the second. The resulting coefficients of $x_c,x_b$ are equal and at least the coefficient of $x_a$. Since the weights sum to $1/2$, the bias is at most $1/(4\sqrt2)+25\sqrt2/48$, attained at $x=(7,5,0)/24$.

\subsection{How can we test the prediction?}\label{app:trial}

Let the detector withhold only the final sign, independently with probability $e$. The experimenter must commit the second probe before learning whether the sign will arrive. Can the surviving letter help recover more than the backup in Fig.~\ref{fig:frontier}?

With the sign summed out, the effects of the two letters are diagonal in the $c,b,a$ basis. Thus if the first letter was $B$, the remaining state is a mixture of the three pairs $X_l\pm Y_l$, with the final letter drawn according to $l$. Knowing $l$ would be at least as useful as getting a letter drawn from it. Even then, the total bias is at most $2\sum_l\sqrt{x_l y_l}$. If the first letter was $A$, the bias is zero.

The written backup attains this bound because we kept it before the last call. The same curve therefore gives the exact recovery tradeoff. For $e<1$ put $\mu=e/(1-e)$. The mean bias to maximize is
\[
 (1-e)(1-2P)+ed=\frac{1-2P+\mu d}{1+\mu}.
\]
For $r=1/2$ and $e=1/9$ the optimal protected design errs $3.7184\%$ with the sign and $17.3018\%$ without. The matrix bound at $\mu=1/8$ and the matching weights in \texttt{check\_sign\_loss.py} give the mean error $0.0522767514484$ within $10^{-13}$. Every intact optimum has mean error $(8P_2+1/2)/9=0.0786695\ldots$ even with optimal recovery.

\topic{A trial with calibrated errors}
Draw the setting uniformly and independently for each trial, keeping it fixed across both calls. Announce loss only after receiving the second probe. Count invalid trials as errors.

To allow for slightly imperfect optimization, consider all strategies with ideal intact error at most $0.026017$. From Eq.~(\ref{eq:strong}) and the lower bound on $P_2$,
\[
 \sqrt{1-C_2^2}\ge 2-\frac{0.026017}{0.026003229}.
\]
So even the best recovery succeeds with probability below $51.63\%$ on loss. Its error then exceeds $0.4837$.

Suppose independent calibration bounds the shift of each mean error, including leakage, by $0.005$. For a strategy near the intact optimum the mean error is at least
\[
 \frac{8(0.026003229)+0.4837}{9}-0.005>0.0718 .
\]
For the protected design it is at most $0.0522767514485+0.005<0.05728$.

In $14\,000$ independent trials allow at most $880$ errors. The corresponding binomial pass probabilities are below $0.000016$ for the first class and above $0.9976$ for the protected design. This tests calibrated accuracy alone. It cannot establish state equality, global optimality or an asymptotic rate.

\section{The power and limitations of quantum memory}\label{app:memory}

What does the memory have to do between calls? We can separate two questions. How much do we gain by using a memory just once? And if we can use it after every call, how well must it preserve a pair of possible states?

\subsection{What can one feedback step achieve?}\label{app:batches}

On the spin detector, divide $n$ calls into two batches. Within a batch we must send all probes at once, but we may entangle them. Between batches we may prepare the next probes using the preceding outputs. A single qubit passed between nearly equal batches gives
\[
 -\log P=(\log 3)n^2/4+O(n\log n)
\]
to the same leading order as arbitrary memory. With just one batch the growth is linear. We first give a bound that works for entangled inputs, then show how to choose the probes.

\topic{All calls in parallel}
In the qubit description of Eq.~(\ref{eq:instrument}) each letter leaves a pure state. For a fixed string of letters take the inner product of the two possible output vectors, retaining their lengths. The sum of these inner products with weight $1$ for every $A$ and $1/3$ for every $B$ is easy to calculate. A single call contributes the operator
\[
 A^\dagger A+B_+^\dagger B_-/3
 =\operatorname{diag}(1/3,1/3,1)
\]
in the order $c,b,a$. For $n$ parallel calls the sum is the expectation of its tensor power and is therefore at least $3^{-n}$ for any joint input.

Taking absolute values and dropping the weights can only increase this sum. The result is the root fidelity, the sum of the absolute overlaps in the separate letter records. Splitting each overlap over the two decisions and applying Cauchy--Schwarz gives an upper bound $\sqrt\alpha+\sqrt\beta$ as in Appendix~\ref{app:error}. Thus $P_n^{\rm par}\ge9^{-n}/4$. Repeating a fixed one-call test gives an exponential upper bound.

\topic{Two probes as a worked example}
For the numerical comparison in the Letter we need a sharper bound. As in Appendix~\ref{app:optimum}, write the possible inputs as $X+Y$ and $X-Y$. The squared lengths $x=\|X\|^2$ and $y=\|Y\|^2$ measure the common and changing parts. A continuation satisfies
\[
 E\ge s x-K(s)y .
\]
Here $E$ is the sum of the two errors. At the final decision $K(s)=s/(1-s)$ for $0\le s<1$. Each choice of $s$ gives a valid lower bound. Once we know the record, we are free to use a different bound for each number $i$ of agreements. Write $s_i$ for that choice.

Recall the three input levels of the detector. Level $b$ always gives $B$, level $a$ always gives $A$, and neither changes the sign. Level $c$ gives $A$ with probability $r$ and $B$ with probability $t=1-r$. In the latter case common and changing parts exchange roles. Two such exchanges cancel.

Take two probes and start with common weight. We want its coefficient to be $s$ for any input using just $c,b$, as in the one-call calculation. For $bb$ both letters are $B$, so $s_0=s$. For $cb$ and $cc$ the conditions are
\begin{align*}
 cb:\quad & r s_1-t K(s_0)=s,\\
 cc:\quad & r^2s_2-2rt K(s_1)+t^2s_0=s .
\end{align*}
In the second line the two mixed records change the sign once, while $BB$ changes it twice. This determines $s_1$ and then $s_2$.

At $r=t=1/2$ take $s=0.08712$. Substitution gives $s_2<0.99987$, inside the allowed interval. At $r=0.48$ the choice $s=0.07890$ gives $s_2<0.99997$. Once we check the other input levels, $2P\ge s$ gives the respective bounds $4.356\%$ and $3.945\%$.

\topic{Why this works for any batch}
A joint input can be expanded in words of length $\ell$ in $c,b,a$, each with its own reference vector. At a fixed letter record, two different surviving words have orthogonal output qubit strings. Indeed on $A$ the possible levels $c,a$ give different qubit levels, and on $B$ so do $b,c$. Hence we may check coefficients one input word at a time, even with entanglement.

There is a way to count the sign exchanges without listing all the records. On $B$, level $c$ causes an exchange with weight $t$, while $b$ keeps the sign with weight one. Adding $t$ times the $b$ contribution to the $c$ contribution balances the two possibilities. Divide by $r$ so the weight on $A$ is one. This gives the table
\[
 \begin{array}{c|cc}
       &\text{no exchange}&\text{exchange}\\ \hline
 A&1&0\\
 B&t/r&t/r
 \end{array}
\]
In this sum the two possibilities on $B$ have equal weight. Even one such $B$ balances the total weights of odd and even numbers of exchanges. To pair them, keep every other slot fixed and switch between the two possibilities at this $B$. The coefficient for a record with $i$ agreements then averages to $[s_i-K(s_i)]/2$.

Put $\lambda=2t/r$. Use the weighted sum in $j$ slots and plain $b$ elsewhere. Its total weight is $(1+\lambda)^j$. If all $j$ slots give $A$, the contribution is $s_j$. For $i<j$ agreements the weight is $\binom ji\lambda^{j-i}$ and the signs balance. Equating the total to $(1+\lambda)^j s$ and solving gives
\begin{equation}\label{eq:batchstep}
 s_j=(1+\lambda)^j s+
 \frac12\sum_{i<j}\binom ji\lambda^{j-i}[K(s_i)-s_i] .
\end{equation}
This includes $s_0=s$. At $j=1,2$ it gives the two equations above. For any $j$ it fixes the coefficient of each word in $c,b$ at $s$, since we can recover $c$ by multiplying the weighted sum by $r$ and subtracting $t$ times $b$.

What about words containing $a$? Replace one such slot by the weighted sum. Its $A$ term reproduces $a$ exactly. The extra $B$ terms are balanced and have nonpositive contribution since $K(s_i)\ge s_i$. Thus the replacement can only lower the coefficient of common weight. Repeat until no $a$ remains. The resulting positive combination of words in $c,b$ has total weight at least one, so the original coefficient was at least $s$.

For changing weight the worst coefficient is at least $-K(s_\ell)$. Indeed if $K(s)-s$ is nonnegative and nondecreasing, the recursion makes $s_j$ nondecreasing in $j$, and the probabilities of all records sum to one. The batch therefore gives
\[
 E\ge s x-K(s_\ell)y
\]
as long as $s_\ell$ lies in the allowed interval. Equation~(\ref{eq:batchstep}) also shows by induction that $s_\ell-s$ is nonnegative and nondecreasing in $s$. The new function $K(s_\ell)-s=[K(s_\ell)-s_\ell]+(s_\ell-s)$ has the same property. Hence we can put another batch before this one.

\topic{Allowing the experiment to abstain}
To find how much one feedback step buys, first let the experiment say \emph{inconclusive} and require every declared answer to be correct. Call the smallest probability of abstention $Q$. The advantage is that we can now use a single straight line and find the probe that attains it. We will then relate $Q$ to the error $P$ when an answer is compulsory.

Suppose the remaining batches have optimal abstention probability $q$ for identical inputs. For two unit inputs with real overlap $v\ge0$, we claim that the optimum is
\[
 F_q(v)=[(1+q)v-(1-q)]_+/2 ,
 \qquad [z]_+=\max(z,0).
\]
Indeed $x=(1+v)/2$, $y=(1-v)/2$, so the formula says to subtract the changing weight $y$ from $qx$ and stop at zero.

With no calls left, a correct declaration has zero probability for one of the states. Hence the whole inner product comes from the inconclusive outcome. The geometric mean of its two probabilities is at least the absolute inner product by Cauchy--Schwarz. Their arithmetic mean is at least as large, giving the bound $x-y$ even for unequal lengths. For unit vectors we can attain $v$ by mapping the inputs to
\[
 \sqrt v\ket?+\sqrt{1-v}\ket+,\qquad
 \sqrt v\ket?+\sqrt{1-v}\ket-
\]
with three orthogonal labels. The inner product is correct and reading the label achieves the bound. Thus we start with $q=1$.

\topic{Adding a batch}
Use $E$ now for the mean abstention probability with the input weights included. If $E\ge qx-y$, we may multiply the right side by any factor $s/q$ between zero and one because $E\ge0$. Thus the batch calculation applies with
\[
 K(s)=Ws,\quad W=1/q,\quad 0\le s\le q .
\]
Equation~(\ref{eq:batchstep}) is now linear. Writing $s_j=sM_j$ and using $\lambda=2$ gives
\[
 M_j=3^j+\frac{W-1}{2}\sum_{i<j}\binom ji2^{j-i}M_i .
\]
Why do the powers $2^{j-i}$ appear? The recursion describes the moments of a random variable that takes steps of size two. Let
\[
 z=\frac{W-1}{W+1}=\frac{1-q}{1+q}.
\]
This is the largest overlap at which the remaining test can be perfect. Take a geometric variable $N$ with $\Pr(N=k)=(1-z)z^k$ for $k=0,1,\ldots$. Conditional on $N>0$, the variable $N-1$ has the original distribution. Consequently the moments of $3+2N$ obey
\[
 M_j=(1-z)3^j+z\sum_{i=0}^j\binom ji2^{j-i}M_i .
\]
Moving the last term to the left gives precisely the preceding recursion, including $M_0=1$. For $z=0$ take $N=0$.

The largest allowed $s$ has $sM_\ell=q$. At that point $K(s_\ell)=1$, so the new lower bound is $q'x-y$, where
\begin{equation}\label{eq:abstain}
 q'=q/M_\ell,\qquad M_\ell=\mathbb E(3+2N)^\ell .
\end{equation}

\topic{A probe that attains the bound}
We will arrange that any record containing $B$ leaves exactly the limiting overlap $z$ for a perfect continuation. Only all agreements can then require abstention.

For the two incoming states of overlap $v$ put $x=(1+v)/2$, $y=(1-v)/2$. First suppose $q'x\ge y$. Give the all-$a$ word opposite amplitudes $\pm\sqrt y$. Give each word made of $c,b$ with $j$ occurrences of $b$ the same positive amplitude in both states, with squared magnitude
\[
 \frac{x\,2^\ell}{M_\ell}\,\mathbb E(N+1/2)^j .
\]
All other amplitudes vanish. To check normalization, sum over the positions of the $b$'s. The binomial formula gives $2^\ell\,\mathbb E(1+N+1/2)^\ell=M_\ell$, so the common weight is $x$ and the overlap is $x-y=v$.

Suppose there is a $B$. The all-$a$ word disappears. In the sum over the remaining words each $A$ must come from $c$ and contributes a factor $1/2$. Each $B$ can come from $b$ or $c$. The $b$ contribution is $N+1/2$ in both the squared norm and the inner product. The $c$ contribution is $1/2$ in the squared norm but $-1/2$ in the inner product because it changes sign. Thus a $B$ contributes $N+1$ to the former calculation and $N$ to the latter.

For $k>0$ occurrences of $B$ the normalized overlap is therefore
\[
 \frac{\mathbb E N^k}{\mathbb E(N+1)^k}=z ,
\]
using the same shift of the geometric distribution. The remaining test can finish without abstaining.

On the all-$A$ record only the all-$c$ and all-$a$ words survive, with weights $x/M_\ell$ and $y$. The first is at least the second by our assumption. The continuation costs $qx/M_\ell-y=q'x-y$, as required. When $q'x<y$ we can first increase the input overlap to the point $q'x=y$ using Appendix~\ref{app:comparison}. This proves $F_{q'}$ for all $v$. On each record only two possible pure states need to pass to the next batch. They fit in one qubit.

\topic{Reading the answer from the rule}
For a single batch $W=1$ initially, so $N=0$ and $Q_n^{\rm par}=3^{-n}$. For a batch of size one, $\mathbb E N=(W-1)/2$ gives
\[
 W'=W(W+2),\qquad W'+1=(W+1)^2 .
\]
Starting with $W=1$ and using one call at a time gives $Q_n=1/(2^{2^n}-1)$. This is exactly the probability of the all-agreement record in Eq.~(\ref{eq:square}). Classical storage gives $3^{-n}$, as shown in Appendix~\ref{app:capacity}.

For example, with four calls in two batches of two, the last batch gives $W=9$. The first gives $W'=9\,\mathbb E(3+2N)^2=1809$. Checking also the splits $1+3$ and $3+1$ gives
\[
 \begin{array}{c|ccc}
 &\text{parallel}&\text{one feedback step}&\text{full feedback}\\ \hline
 Q&1/81&1/1809&1/65\,535
 \end{array}
\]
The bound $q'x-y$ holds even for unequal lengths. If a record controls the next batch size, the smallest available $q'$ is valid on every choice. Both $x$ and $y$ add over the outcomes of a common instrument, since they are squared norms. Working backwards over the allowed choices shows that choosing the sizes adaptively cannot beat the best fixed schedule for the same budgets.

\topic{From abstention back to error}
For any schedule, including optimization with a batch budget, we claim
\begin{equation}\label{eq:comparebatch}
 2^{-n-4}Q\le P\le Q/2 .
\end{equation}
Guess on abstention to obtain the upper bound. For the lower bound recall the last-measurement line $E\ge s x-s y/(1-s)$, now for the \emph{sum} of errors. On $0\le s\le\eta/(1+\eta)$ we may replace $s/(1-s)$ by the larger coefficient $(1+\eta)s$. This has exactly the linear form used for abstention.

Thus the same update $G_\ell(W)=WM_\ell(W)$ applies in both calculations. For abstention start at $W=1$ with endpoint $1/W$. For error start at $\widetilde W=1+\eta$ with endpoint $\eta/\widetilde W$. A batch divides each endpoint by its corresponding $M_\ell$, so these formulas stay valid after every step. For the identical inputs at the start of the experiment we obtain
\[
 Q=1/W,\qquad 2P\ge\eta/\widetilde W .
\]
We need to bound how much the little change in the starting value can grow.

Let $N'$ be an independent copy of $N$ and put $f(k)=(3+2k)^\ell$. In terms of $z=(W-1)/(W+1)$ we have
\[
 G_\ell(W)=(1+z)\sum_{j\ge0}z^j f(j).
\]
Differentiating the series pairs $f(j)$ with $f(j+1)$, each with coefficient $(j+1)z^j$. Since $dz/dW=(1-z)^2/2$ and $N+N'=j$ has probability $(j+1)(1-z)^2z^j$, this gives
\[
 G_\ell'(W)=\tfrac12\mathbb E[f(N+N')+f(N+N'+1)] .
\]
The bases of both powers are at most $(3+2N)+(3+2N')$. Using $(a+b)^\ell\le2^{\ell-1}(a^\ell+b^\ell)$ gives $G_\ell'\le 2^\ell M_\ell$. Dividing by $G_\ell/W=M_\ell$ shows that a batch multiplies a difference of logarithms by at most $2^\ell$.

Across $n$ calls these factors multiply to $2^n$. Set $\eta=2^{-n-2}$. Then $\log(\widetilde W/W)\le2^n\log(1+\eta)\le1/4<\log 2$. Thus $\widetilde W\le 2W$, proving Eq.~(\ref{eq:comparebatch}). Taking the largest allowed values of $W$ and $\widetilde W$ preserves the comparison. For the error bound the largest $\widetilde W$ gives a common, weaker line on every branch, so the same argument covers adaptive batch sizes.

\topic{Why nearly equal batches suffice}
Suppose the last batch has $b$ calls and the first $a$. After the last batch we have $W=3^b$. The next update multiplies $W$ by a moment of order $a$. For any size $\ell$,
\[
 (W+2)^\ell\le M_\ell\le\ell!\,[3(W+1)/2]^\ell .
\]
The lower bound is Jensen's inequality. For the upper bound use $(3+2N)^\ell\le3^\ell (N+1)\cdots(N+\ell)$. The expectation of the product is $\ell!/(1-z)^\ell$ by summing $\binom{N+\ell}{\ell}$ against the geometric probabilities.

Thus a batch of size $\ell$ takes $\log W$ to $(\ell+1)\log W+O(\ell\log(\ell+1))$. For two batches the leading term is $ab\log3$, and Eq.~(\ref{eq:comparebatch}) changes the logarithm by at most $O(n)$. The product $ab$ is largest for nearly equal sizes, giving the quadratic rate stated at the start.

For fixed $k\ge2$ batches, the leading term is $\log 3$ times the product of their sizes. Replacing each $\ell+1$ by $\ell$ costs $O_k(n^{k-1})$, and each moment estimate contributes at most $O(n\log n)$ multiplied by at most $k-2$ further factors of order $n$. Optimizing the product gives
\[
 -\log P=(\log3)(n/k)^k+O_k(n^{k-1}\log n).
\]

\subsection{How widely can the memory be shared?}\label{app:tensor}

Return to the arbitrary channels of Theorem~\ref{thm:classification}. We now allow a memory after each call. Suppose the memory could deliver the same reduced state to $m$ receivers. How well can we discriminate the channels if we get only one of these outputs?

\topic{What crosses between calls}
An $m$-shareable memory $\M$ has a joint implementation with $m$ outputs, each of which, taken alone, implements $\M$ on every input. The outputs may be correlated. For $m\ge2$ the environment of the first output can supply a second one. Such a memory is called antidegradable. It has zero unassisted quantum capacity, since any successful code would allow the same unknown qubit to be recovered twice~\cite{smith}. Related tests of memory address coherence or dimension~\cite{rosset,ohst}.

Write $P_n^{[m]}$ for the infimum error when we may choose any such finite-dimensional memory between successive calls. We may keep unlimited classical records and use them to choose the memory. Operations and auxiliary systems within a round are unrestricted. No other quantum system or shared entanglement crosses rounds.

The following fixed memory will suffice~\cite{smith}. Give it $m$ qubits in their symmetric subspace. It keeps the first and discards the others,
\begin{equation}\label{eq:memory}
 \B_m(\rho)=\tr_{2,\ldots,m}\rho,\qquad
 \rho\text{ on }\mathrm{Sym}^m(\mathbb C^2).
\end{equation}
If the next step needs a pair of pure states $x,y$ of overlap $t$, the encoder can prepare $x^{\otimes m},y^{\otimes m}$ from a pair of overlap $t^m$. The two inner products coincide, so this is an isometry on their span. Each receiver then has the required state.

\topic{Why no other memory can do better for a perfect test}
Suppose the largest overlap from which a perfect continuation is possible is $t$. We claim that immediately \emph{before} storage the largest possible overlap is $t^m$.

First fix a classical record. Let $U,V$ be the two possible supports of the state received by one user. As in Appendix~\ref{app:comparison}, the largest overlap between unit vectors in these supports is at most $t$. Equivalently, projecting a vector from $V$ onto $U$ shortens it by a factor at most $t$.

Every receiver has the same marginal. Under the first hypothesis the joint state must therefore be supported in $U^{\otimes m}$. Indeed a projection onto the complement of $U$ at any one receiver has probability zero. Under the other hypothesis the support lies in $V^{\otimes m}$. Projecting from the second product space onto the first has norm at most $t^m$, since the projection acts separately on the $m$ factors. An extra environment leaves this bound unchanged.

The encoder may also report a classical outcome $j$. Keep the systems discarded by the encoder and the joint memory for the calculation. This gives one pure vector for each setting on branch $j$, with squared lengths equal to the probabilities $p_j,q_j$ of that outcome. The original inner product is the sum of the inner products on those branches, so its modulus is at most
\[
 t^m\sum_j\sqrt{p_jq_j}\le t^m .
\]
The same Cauchy--Schwarz argument applies to an integral. Outcomes possible in just one case contribute zero. The symmetric memory attains the claimed bound.

Combining this step with the one-call rule of Appendix~\ref{app:comparison} gives the largest overlap $c_n^{[m]}$ of two hints allowing a perfect test,
\begin{equation}\label{eq:rec}
 c_0^{[m]}=0,\quad c_{n+1}^{[m]}=f_m(c_n^{[m]}),\quad f_m(t)=g(t^m).
\end{equation}
For the last call no memory is needed. The starting value zero is unchanged by taking its $m$th power.

Each call can separate the hints, while each use of the memory limits how much of that separation survives. The transition occurs when the two effects first balance.

\begin{samepage}
\begin{sharingrestatement}[Memory shareability threshold]
For $I\notin\sS$ and $h>1$ put
\begin{equation}
 m_* = \inf_{0<u<1,\ g(u)<1}\frac{\log u}{\log g(u)},
 \qquad \inf\varnothing=\infty .
\end{equation}
For $m<m_*$, the fixed memory $\B_m$ attains the unrestricted regime. At finite height $-\log P_n^{[m]}=L_m h^n+O(n)$ with $L_m>0$ and $L_1=L$. At infinite height a finite test is perfect. For $m\ge m_*$, $-\log P_n^{[m]}=\Theta(n)$. Exponential pairs stay exponential for every $m$.\par
\end{sharingrestatement}
\end{samepage}

\topic{Where the change occurs}
The iteration starts at zero and is nondecreasing. It stays below one by a fixed amount precisely when some $0<t<1$ satisfies $g(t^m)\le t$. Indeed such a $t$ is an upper bound on every iterate. Conversely, any limit below one is a fixed point by continuity, and is positive because $g(0)>0$.

Put $u=t^m$. The condition becomes $g(u)\le u^{1/m}$. Since $\log g(u)<0$, taking logarithms and dividing gives
\[
 m\ge\frac{\log u}{\log g(u)} .
\]
The ratio exceeds one since $g(u)>u$. It tends to infinity as $u$ approaches zero because $g(0)>0$. At the other end it also tends to infinity. Either $g$ reaches one early, or $1-g(u)$ is of order $(1-u)^h$ with $h>1$. Thus a finite infimum is attained. This is why equality belongs to the exponential side.

Below the threshold, $c_n^{[m]}$ tends to one. At infinite height $g$ reaches one early, so finitely many calls suffice. At finite height the identity
\[
 1-t^m=(1-t)(1+t+\cdots+t^{m-1})
\]
shows that replacing $t$ by $t^m$ leaves the power $h$ unchanged. For $x_n=-\log(1-c_n^{[m]})$ the geometric sum in Appendix~\ref{app:power} gives
\begin{equation}\label{eq:constant}
 L_m=\lim_n h^{-n}x_n,\qquad x_n=L_m h^n+O(1).
\end{equation}
The same argument gives $L_m>0$ and the same numerical bound on the limit, using $f_m$ in place of $g$.

Starting with the normalized sum of Alice's hints gives $2P_n^{[m]}\le 1-c_n^{[m]}$ using $\B_m$. This is an achievable error. It leaves open a different possibility. Could a tester that accepts a small error at every step evade the limit on a perfect test?

\topic{How a memory changes the error bound}
We return to the notation of Eq.~(\ref{eq:line}). Here $t$ is an overlap threshold and $r$ the slope of the error bound. For unit inputs with real overlap $v$ the sum of errors is at least $r(v-t)$. We claim that going backwards through one $m$-shareable memory changes the threshold and slope to
\begin{equation}\label{eq:memstep}
 \left(t^m,\,\frac{r}{m C_m(t)}\right),\quad
 C_m(t)=1+2^m+\frac{4m}{t^{m-1}}
\end{equation}
for $m\ge2$ and $0<t<1$. For $m=1$ use $C_1(t)=1$.

Before proving the claim, let us see why it finishes the theorem. Go back through a memory and then a channel call, using Eq.~(\ref{eq:slope}). The combined rule is
\[
 (t,r)\longmapsto
 \left(g(t^m),\,\frac{\mu t^m}{2m C_m(t)}r\right).
\]
One can store the final classical decision, so this rule also applies to the last call. Within each round we keep discarded systems for the calculation. At the boundary we apply the memory rule separately on each classical outcome and sum the errors. A common encoder preserves the sum of the inner products and the sums of squared norms. This also works with integrals over records.

If $g(t^m)\le t$, we can replace the new threshold by $t$, weakening the bound. Reuse it on every call. The slope loses only a fixed factor each time, which gives an exponential lower bound on error for identical initial states. Repetition of a fixed measurement gives the matching exponential upper bound. Pairs already in the exponential regime of Theorem~\ref{thm:classification} remain there because the memory restriction cannot improve the unrestricted optimum.

Below the sharing threshold at finite height, start at $t_0=e^{-Cn}$ and slope $2t_0$ as in Appendix~\ref{app:error}. The first slope is of order $e^{-2mCn}$ for fixed $m$. Every later threshold is at least $g(0)>0$, so the final slope is at least $e^{-O(n)}$. The logarithmic estimate in Appendix~\ref{app:power} still applies. Indeed replacing $t$ by $t^m$ can only decrease a difference measured in $-\log(1-t)$, since
\[
 \frac{d[-\log(1-t^m)]}{d[-\log(1-t)]}
 =\frac{m t^{m-1}}{1+t+\cdots+t^{m-1}}\le1 .
\]
Thus $2P_n^{[m]}\ge e^{-x_n-O(n)}$. This is the required converse once we establish Eq.~(\ref{eq:memstep}).

\topic{From one receiver to all of them}
Fix the procedure after storage. Its chance of a wrong answer is a linear function of the state it receives. Write $F_0,F_1$ for its two error effects. On unnormalized inputs $u,v$ the sum of errors is
\[
 \langle u|F_0|u\rangle+\langle v|F_1|v\rangle .
\]
Move these terms to the right of the overlap in Eq.~(\ref{eq:line}). The bound for one receiver now reads
\begin{equation}\label{eq:singleout}
 \begin{aligned}
 2\operatorname{Re}\langle u|v\rangle
 &\le \langle u|A|u\rangle+\langle v|B|v\rangle,\\
 A&=tI+2F_0/r,\qquad B=tI+2F_1/r .
 \end{aligned}
\end{equation}
In particular $A,B\ge tI$. Fix $u$ and minimize the right side minus the left over $v$. The minimum occurs at $v=B^{-1}u$, so
\[
 B^{-1}\le A,\qquad B^{-1}\le I/t .
\]
The first bound involves the error under hypothesis zero. The second holds however large the error is. We will use both.

On the joint system put $A_i$ on receiver $i$, leaving the other receivers alone, and likewise for $B_i$. We need the two sums
\[
 S=\sum_i(A_i-tI),\qquad T=\sum_i(B_i-tI).
\]
Why sums? The receivers have identical marginal states. The expectation of $S$ under hypothesis zero is therefore $2m/r$ times the error at the one receiver we use. The expectation of $T$ gives the corresponding quantity under hypothesis one. A product would depend on correlations we never observe.

Our goal on the joint system is thus
\begin{equation}\label{eq:tensor}
 \begin{aligned}
 2\operatorname{Re}\langle u|v\rangle
 &\le t^m(\|u\|^2+\|v\|^2)\\
 &\quad+C_m(t)\big(\langle u|S|u\rangle+\langle v|T|v\rangle\big).
 \end{aligned}
\end{equation}
Apply this to the two possible outputs of the joint implementation, keeping its environment so their inner product is preserved. The preceding observation about the two sums then gives Eq.~(\ref{eq:memstep}).

\topic{Replacing a product by a sum}
For two receivers, subtract $t^2I$ from the product of the two inverses. Change one factor at a time,
\begin{align*}
 B_1^{-1}B_2^{-1}-t^2I
 &=(B_1^{-1}-tI)B_2^{-1}+t(B_2^{-1}-tI)\\
 &\le (A_1-tI)/t+t(A_2-tI).
\end{align*}
In the first term we replaced $B_1^{-1}$ by $A_1$ first. Only then did we use $B_2^{-1}\le I/t$, since $A_1-tI$ is positive. Operators on different receivers commute.

For $m$ receivers put $Y=B_1\cdots B_m$. Each of the $m$ differences in $Y^{-1}-t^m I$ has one factor $B_i^{-1}-tI$. Replace it by $A_i-tI$ as above. Each remaining factor is either $tI$ or an inverse bounded by $I/t$. Thus
\begin{equation}\label{eq:reserve}
 Y^{-1}\le t^m I+t^{1-m}S .
\end{equation}
We have controlled the inverse on the entire space. We still need a bound for $Y$ itself.

Consider a vector $v_0$ on which every factor $B_i$ has eigenvalues at most two. More precisely, expand in a joint eigenbasis of the $B_i$ and keep just the terms satisfying this condition. The same subtraction, now for $Y$, gives on these terms
\[
 Y\le t^m I+2^{m-1}T .
\]
Every omitted term has some $B_i>2$ and hence $T\ge I$. The expectation of $T$ therefore bounds the squared length of the omitted part.

\topic{Putting the two estimates together}
Split $v=v_0+v_1$ as above and make the analogous split $u=u_0+u_1$ using the $A_i$. These are two different orthogonal decompositions. For brevity write $S(u)=\langle u|S|u\rangle$ and likewise for $T$. Then $S(u)=S(u_0)+S(u_1)$ and $S(u_1)\ge\|u_1\|^2$, with the same statements for $v$ and $T$.

We have four inner products to bound. The one between the two omitted parts costs at most
\[
 2\operatorname{Re}\langle u_1|v_1\rangle
 \le\|u_1\|^2+\|v_1\|^2\le S(u_1)+T(v_1).
\]
Group the other three by writing their sum as
\[
 \tfrac12\langle u_0+2u_1|v_0\rangle
 +\tfrac12\langle u_0|v_0+2v_1\rangle .
\]
Each term now has one vector on which we can bound the product. For example, for any $w$ use Cauchy--Schwarz on $Y^{-1/2}w$ and $Y^{1/2}v_0$ to get
\begin{align*}
 2\operatorname{Re}\langle w|v_0\rangle
 &\le\langle w|Y^{-1}|w\rangle+\langle v_0|Y|v_0\rangle\\
 &\le t^m(\|w\|^2+\|v_0\|^2)\\
 &\quad +t^{1-m}S(w)+2^{m-1}T(v_0).
\end{align*}
Take $w=u_0+2u_1$. For the second term interchange $A,B$ and $u,v$, then average the two bounds.

To check the constant, the coefficient of $S(u_0)$ is $(t^{1-m}+2^{m-1})/2$. For $S(u_1)$ we get $2t^{1-m}$ from the factor two in $w$, another one from the omitted pair, and at most $2t^m$ from bounding $2t^m\|u_1\|^2$. The coefficients for $T$ are the same. All are at most $C_m(t)$ in Eq.~(\ref{eq:memstep}). This proves Eq.~(\ref{eq:tensor}), with no commutation assumption on $A$ and $B$.

\subsection{What changes at five receivers?}\label{app:five}

For the spin detector, Appendix~\ref{app:squaring} gives $g(s)=1-(1-s)^2/2$. Thus $g(t^m)>t$ precisely when
\[
 (1-t^m)^2<2(1-t).
\]
We need this for every $0<t<1$. The left side increases with $m$, so two checks settle all sharing levels.

Here $t$ is the target overlap. For four receivers divide by $1-t$ and factor the numerator. We must bound $(1-t)(1+t)^2(1+t^2)^2$. Its derivative has the sign of $1+t+t^2-7t^3$. Dividing by $t^3$ gives a strictly decreasing function with a zero between $0.671$ and $0.673$. At the maximum the product is therefore at most
\[
 0.329(1.673)^2(1+0.673^2)^2<2 .
\]
For five receivers just take $t=3/4$. Then $(1-t^5)^2>1/2=2(1-t)$. The iteration cannot pass this value of $t$. Thus four receivers still allow doubly exponential decay, while five or more allow only exponential decay.

\subsection{Does greater capacity mean a better memory?}\label{app:capacity}

On this same detector the symmetric memory $\B_2$ has zero quantum capacity and gives $-\log P_n(\B_2)=L_2 2^n+O(n)$ with $L_2>0$. Compare it with a qubit memory that flips the phase with fixed probability $0<p<1/2$.

Write $\Delta$ for complete dephasing in the computational basis, which removes the off-diagonal entries. A random phase flip multiplies these entries by $1-2p$. Thus its channel has the decomposition
\[
 \D_p=(1-2p)\,\mathrm{id}+2p\Delta .
\]
In this realization there is probability $(2p)^{n-1}$ that every use of the memory dephases completely. Even if we announce this event, the experimenter has only classical storage on this part of the experiment. We therefore need a bound that holds for \emph{every} strategy using classical records.

\topic{What a classical record can retain}
Condition on any past record possible under both settings. The next probe must be the same for both. Let its weights in Eq.~(\ref{eq:instrument}) be $p_c,p_b,p_a$. The inner products on the two letters are $p_c/2+p_a$ and $p_b-p_c/2$.

Write the conditional probabilities of the next classical outcome $z$ as $p(z)$ and $q(z)$. Their root fidelity is $F=\sum_z\sqrt{p(z)q(z)}$. On each letter, splitting the inner product of the two states over the outcomes and applying Cauchy--Schwarz bounds its absolute value by the corresponding sum of square roots. Forgetting the letter can only increase that sum. Thus the next record has root fidelity at least
\[
 p_c/2+p_a+|p_b-p_c/2|\ge 1/3 .
\]
For the last inequality the expression is the larger of $p_a+p_b$ and $1-2p_b$. If $p_b\ge1/3$ the first suffices, and otherwise the second does.

When a new outcome is appended, each old record contributes its previous square-root weight times the root fidelity of the conditional laws. Iterating gives $F\ge3^{-n}$ for the full record. If no wrong answer is allowed, only the inconclusive records can occur under both settings. Their mean probability is at least $F$, so $Q\ge3^{-n}$. Repeating the optimal one-call test and abstaining only if all $n$ tests abstain attains equality.

If we do allow errors, the total variation distance of the two record laws is at most $\sqrt{1-F^2}$. Factor $p(z)-q(z)$ as the product of the sum and difference of the two square roots and apply Cauchy--Schwarz. Thus even the best decision has error at least $(1-\sqrt{1-F^2})/2\ge F^2/4$. Keeping just the event that every use dephases gives
\[
 P_n(\D_p)\ge(2p)^{n-1}P_n^{\rm cl}
          \ge (2p)^{n-1}9^{-n}/4 .
\]
Repeating a fixed one-call test and taking a majority vote gives an exponentially small error without any quantum storage.

The capacity of $\D_p$ is $1-H_2(p)$ qubits per use, where $H_2$ is the binary entropy in bits~\cite{dephase}. It approaches one as $p$ tends to zero. Yet for every fixed $p>0$ in this range the error eventually falls more slowly than it does with $\B_2$.

We can even match the input dimensions. Precede $\D_p$ by a map from three levels that preserves the qubit subspace and resets its complement. Each version simulates the other locally. The comparison allows one use of the memory between calls, unlimited classical records and no other quantum link.

\end{document}